\documentclass[letterpaper,twocolumn,10pt]{article}
\usepackage{usenix}

\usepackage{tikz}
\usepackage{amsmath}

\usepackage{filecontents}

\usepackage{graphicx}
\usepackage{booktabs,tabularx,array,amssymb,makecell,multirow,subcaption}
\newcommand{\code}[1]{\texttt{\detokenize{#1}}}

\begin{document}

\date{}

\title{\Large \bf ContextAuth: Continuous Authentication for \\
	  Cross-Application Task-Level Semantic Context Abstraction}

\ifdefined\AnonymousSubmission
  \author{{\rm Anonymous Authors}}
\else
  \pagestyle{empty}
  \author{
    {\rm Junchao Ma\textsuperscript{1,2}, Kun Zhang\textsuperscript{1,2}, Zeyu Li\textsuperscript{1,2}, and Bibo Tu\textsuperscript{1,2}}\\
    \textsuperscript{1}\,Institute of Information Engineering, Chinese Academy of Sciences, Beijing, China\\
    \textsuperscript{2}\,School of Cyber Security, University of Chinese Academy of Sciences, Beijing, China\\
    \{majunchao, zhangkun, lizeyu, tubibo\}@iie.ac.cn
  }
\fi

\maketitle

\begin{abstract}
Behavioral continuous authentication on smartphones is strongly conditioned on the task being performed. Existing context-aware systems commonly rely on application identity, yet modern “super apps” encompass heterogeneous tasks, while semantically equivalent interactions frequently recur across otherwise unrelated applications. This application--task mismatch forces a global authenticator to absorb task-induced behavioral variance, thereby limiting its ability to generalize across applications.

We present ContextAuth, a privacy-minimized task-conditioning architecture for mobile continuous authentication. An Android Accessibility collector observes the visible UI hierarchy, while a rule-based on-device policy removes text, content descriptions, resource identifiers, and other potentially sensitive content-bearing fields prior to transmission. The server-side router consumes only sanitized structural features and outputs calibrated probabilities over a predefined set of interaction semantics. Depending on routing uncertainty, ContextAuth invokes one or more task-specific behavioral experts or falls back to a global authentication model to produce the final authentication score. Extensive experimental evaluation shows that the router achieves a test macro-F1 score of 99.15\% in task-state classification. In continuous authentication, ContextAuth reduces the EER by 60.71\% compared with the global-model baseline and decreases the average numbers of false accepts and false rejects per hour by 64.08\% and 59.59\%, respectively. These results suggest that conditioning authentication on task semantics can mitigate task-induced uncertainty, thereby improving the stability and robustness of continuous authentication without relying on application identity or UI context as authentication credentials.
\end{abstract}

\section{Introduction}
Smartphones mediate access to financial accounts, enterprise services, and identity credentials. Passwords, PINs, unlock patterns, and biometric mechanisms provide strong assurance at session entry, but they do not continuously verify the operator of an unlocked device. If physical control changes after initial authentication---for example, through theft, opportunistic access, temporary lending, or a snatch-and-use attack---the assurance established at unlock can quickly become stale. Continuous authentication (CA) addresses this gap by repeatedly estimating whether the current operator remains the enrolled user and by triggering reauthentication, privilege reduction, or device locking when confidence falls below a security threshold~\cite{riva2012progressive,hintze2019cormorant,gonzalez2019leveraging}.

A fundamental difficulty is that behavioral biometrics are task dependent. The same user may exhibit substantially different touch and motion patterns while watching video, entering text, scrolling a feed, reviewing a document, or annotating a page. Conversely, different users performing a tightly constrained interaction may exhibit partially overlapping behavior. A single global authenticator must therefore model both identity variation and heterogeneous task-induced variation. This can increase false rejects when legitimate task changes are mistaken for identity changes, or increase false accepts when the decision boundary is relaxed to accommodate heterogeneous behavior. Prior work consequently conditions authentication on activity, posture, device placement, or interaction context~\cite{primo2014context,lee2017implicit,shi2021fine,huh2023long,cai2024famos}.

The context variable itself must also be informative without creating a new privacy channel. Location, ambient audio, network activity, and detailed application histories can expose sensitive information and increase sensing, communication, and processing cost~\cite{de2018secure,kravsovec2020not,buriro2021risk,hintze2019cormorant}. Application identity is inexpensive, but it is increasingly misaligned with the interaction that generated the behavioral evidence~\cite{feng2014tips,canfora2017mobile,mahbub2019continuous,zhu2019riskcog}. A single package may combine messaging, payment, media consumption, text editing, and embedded mini-apps, while the same interaction pattern may appear in many packages. Application-level context therefore conflates behaviorally distinct tasks within one app and artificially separates equivalent tasks across apps. We call this mismatch the \emph{context abstraction gap}.

ContextAuth aims to narrow this gap by using sanitized UI structure to route behavioral evidence to task-specific authenticators. The device applies a deterministic, remotely updateable, versioned redaction policy before any context leaves the device. The transmitted representation contains coarse widget families, counts, hierarchy depth, quantized geometry, Boolean state/capability indicators, and observation-quality metadata, but no screen text, entered text, content-description values, exact resource identifiers, or touch trajectories. A lightweight router returns all five task probabilities in a fixed order and adaptively selects the smallest probability-ranked expert set whose cumulative mass reaches a validation-selected threshold, subject to a bounded maximum fan-out. If the required mass cannot be accumulated within this bound, or if the context is missing, stale, or policy-blocked, the system invokes a global model or escalates to explicit authentication.


This paper makes four contributions:

\textbf{Task-semantic context for continuous authentication.} We identify the application--task context abstraction gap and formulate mobile context as a compact, cross-application task space used exclusively for routing behavior-only authenticators.

\textbf{A privacy-minimized Android context pipeline.} We design an Accessibility-based collector with deterministic, versioned on-device redaction and explicit failure semantics for sensitive, missing, or stale observations.

\textbf{Uncertainty-aware multi-expert authentication.} We define five interaction experts, calibrated cumulative-mass routing with bounded adaptive fan-out, and a global fallback. The router emits no identity score, and selected expert outputs are fused at the calibrated score level.

\textbf{A leakage-resistant evaluation protocol.} We separate task labels from identity supervision; use session-, segment-, and application-disjoint splits as required by each claim; and evaluate routing, authentication, attacks, and system overhead separately.

\section{Background and Related Work}
\subsection{Context-conditioned continuous authentication}
Continuous authentication systems use touch behavior, keystrokes, device motion, gait, voice, face, wrist motion, network activity, environmental signals, and cross-device evidence~\cite{lee2017implicit,shi2021fine,huh2023long,de2018secure,kravsovec2020not,mare2014zebra,mare2019continuous}. These signals depend not only on identity but also on the conditions under which they are generated. Matching device placement improves motion-based authentication~\cite{primo2014context}; separating stationary and moving states reduces FAR and FRR~\cite{lee2017implicit}; context-specific pattern-unlock models reduce EER under heterogeneous operating conditions~\cite{shi2021fine}; and long-term keystroke authentication uses motion state to reduce false rejects caused by behavioral drift~\cite{huh2023long}. ADLAuth models activities such as walking, sitting, standing, and stair use~\cite{malik2019adlauth}, while FAMOS combines touch and inertial sensing across activity states for payment authentication~\cite{cai2024famos}. Collectively, these systems motivate treating context as a conditioning variable for behavioral evidence rather than pooling observations from incompatible conditions.

\subsection{Interaction, application, and risk context}
Action-specific systems train separate models for taps and swipes~\cite{mahfouz2024b2auth}, distinguish tap and directional-swipe behavior in security-sensitive applications~\cite{yang2019behavesense}, or decompose pattern unlock into local structures~\cite{shi2021fine}. Such action-level conditioning reduces variation among explicit gestures, but it does not fully represent low-interaction states such as passive video viewing or document review.

Application-level approaches profile application usage or combine behavior with the foreground application~\cite{li2011behaviour,li2014active,feng2014tips,khan2014towards}. Other systems use application sequences, web browsing, location, and application-access patterns as identity or risk features~\cite{neal2015mobile,canfora2017mobile,fridman2016active,mahbub2019continuous,alzubaidi2019data,alotaibi2019novel,ashibani2019behavior,ashibani2019user,ashibani2020multi,zhu2020espialcog,zhu2019riskcog}. Risk-adaptive systems instead use context to determine when authentication is required or how strong it should be: CASA adapts to location~\cite{hayashi2013casa}; Progressive Authentication combines placement, recent PIN entry, voice, and nearby trusted devices~\cite{riva2012progressive}; and other systems incorporate transaction, device, network, time, location, and cross-device state~\cite{buriro2021risk,hintze2019cormorant}. In contrast, ContextAuth uses task context to decide \emph{which behavioral model interprets the current evidence}; neither package identity nor task identity is an authentication feature.

\subsection{Cross-device and environmental context}
Cross-device systems correlate terminal input with wrist or smartphone motion to establish physical causality~\cite{mare2018saw,mare2014zebra,mare2019continuous}. Related mechanisms compare phone pose with a QR scanner's estimate~\cite{wu2024you} or match motion between a smart object and a wearable~\cite{wu2022use}. Environmental systems combine audio, illumination, battery, network, or office sensors~\cite{de2018secure,kravsovec2020not}, detect owner departure through active acoustics~\cite{chen2020chaperone}, or construct challenges from first-person episodic context~\cite{nguyen2025transient}. These signals can extend coverage but may require additional trusted devices, infrastructure, or privacy-sensitive sensing. ContextAuth is complementary: it targets a single smartphone and derives only a task-routing signal from the sanitized structure of the currently visible interface.

\subsection{Research gap}
Existing context abstractions describe physical state, explicit actions, application identity, environmental conditions, or risk~\cite{eberz2018your,frank2012touchalytics,fereidooni2023authentisense}. They do not directly model the many-to-many relation between modern applications and the interaction modes that generate authentication evidence. Package-level context is simultaneously too coarse to distinguish heterogeneous tasks inside a multifunctional app and too application-specific to share models across equivalent tasks~\cite{mahbub2019continuous,khan2014towards,olarewaju2026privacy}. ContextAuth therefore treats task semantics as an explicit routing variable and evaluates both cross-application routing generalization and the downstream security cost of routing errors.

\section{Threat Model and Scope}
\label{sec:threat_model}

\subsection{System and security objective}
We consider an Android device enrolled to a legitimate user. The user first completes the platform's initial authentication mechanism, such as a PIN, fingerprint, or face match. While the device remains unlocked, ContextAuth periodically evaluates behavior windows to determine whether the current operator remains the enrolled user. The primary objective is to detect \emph{post-authentication device takeover}: an attacker obtains control after the legitimate user has authenticated and attempts to continue operating under the previously established confidence. An authentication failure occurs when the attacker remains accepted beyond the configured decision horizon or completes a protected action without triggering the configured response. ContextAuth complements rather than replaces platform authentication.

\subsection{Adversaries}
We assume that the attacker is well acquainted with prior work on continuous authentication, such as global authentication and application-context-aware continuous authentication. The attacker may freely choose applications, alter their grip or posture, generate arbitrary touch input, and attempt to imitate the victim's observable behavior.

\paragraph{A1: Opportunistic takeover.}
The attacker obtains an unlocked device without victim-specific behavioral traces and operates it naturally. This covers theft, unauthorized use of an unattended device, and temporary or opportunistic access.

\paragraph{A2: Informed mimicry.}
The attacker has some knowledge of traditional continuous authentication systems, has observed the victim, and attempts to imitate the victim's grip, movements, touch rhythm, or commonly performed tasks.

\paragraph{A3: Victim-specific behavior-channel replay.}
As a stress test for experts using inertial signals, the attacker can inject, replay, or transform a subset of previously recorded victim IMU sequences at the behavior-channel boundary while independently generating the current UI interaction. This is a limited channel-compromise model: the attacker cannot also replace the sanitized Accessibility stream, monotonic event order, freshness metadata, policy version, or final access-control decision. An attacker able to synchronously forge every context and behavior channel with valid freshness, or to compromise the operating system and model store, exceeds the protection boundary of a software-only continuous authenticator.

\subsection{Trusted components and non-goals}
We trust the Android kernel, Accessibility framework, monotonic clock, collector, authentication service, server backend, model store, and final enforcement mechanism. We exclude complete compromise of these components; direct modification of access-control decisions; synchronized replay of all trusted channels; replacement of trusted sensors; denial-of-service attacks whose sole aim is repeated rejection or locking; coercion of the legitimate user; attacks on the initial authenticator; and unrelated vulnerabilities in the operating system or target applications. These threats require complementary platform security, trusted hardware, and account-recovery mechanisms.

\subsection{Privacy scope}
The routing pipeline does not require screen pixels, screen text, entered text, content-description values, audio, network payloads, or location traces. Nevertheless, UI hierarchy and geometry can reveal coarse interaction information. We therefore treat sanitized structure as potentially sensitive, minimize it on device, encrypt it in transit, retain it only as required. The intended deployment is an enterprise-managed Android environment with heterogeneous and resource-constrained devices; compute-intensive training and expert inference may execute on an enterprise-controlled server.

\begin{figure*}[t]
	\centering
	\includegraphics[width=\linewidth]{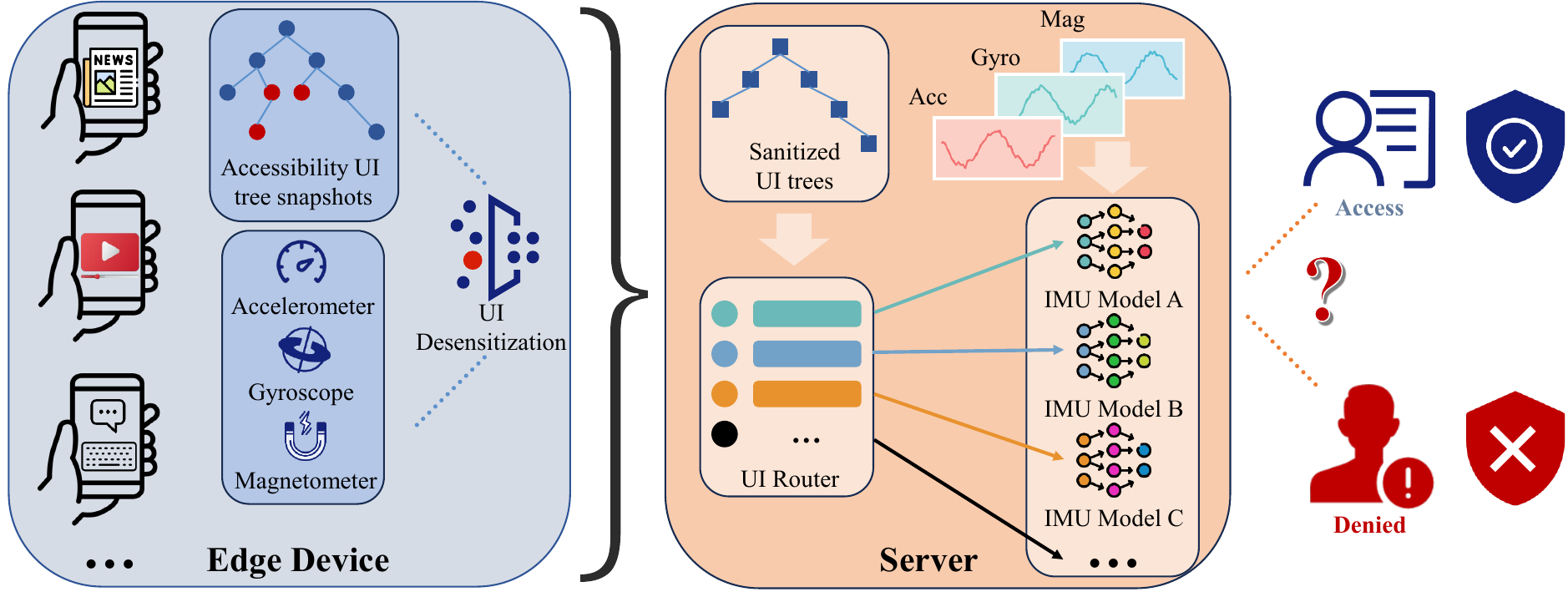}
	\caption{Design of ContextAuth.}
	\label{fig:ContextAuth}
\end{figure*}

\section{System Design}
\label{sec:design}

\subsection{Overview and design goals}
As shown in Figure~\ref{fig:ContextAuth}, ContextAuth separates two logical channels. The \emph{context channel} collects and redacts UI structure, validates incoming records, and produces a causal task posterior. The \emph{behavior channel} extracts inertial and coarse interaction-timing features and evaluates task-conditioned identity experts. Context is used only by the routing layer to select and weight behavior-only experts; it is never used as independent identity evidence.

The design follows five requirements:
\begin{enumerate}
\item context is a dynamic interaction task, not a static package identifier;
\item routing uses no screen or input content;
\item every online decision is causal and uses only observations available by decision time;
\item missing, stale, or policy-violating observations produce explicit states rather than ordinary feature vectors; 
\item insufficient or inconsistent evidence causes a global fallback, abstention, or step-up authentication rather than silent acceptance.
\end{enumerate}

\begin{table}[t]
	\centering
	\small
	\caption{Closed-set task semantics used by the current prototype.}
	\label{tab:task_taxonomy}
	\begin{tabular}{@{}cc@{}}
		\toprule
		\textbf{Label} & \textbf{Interaction semantic} \\
		\midrule
		$I_0$ & Handheld video viewing \\
		$I_1$ & Text entry and editing \\
		$I_2$ & Discrete tapping and option scrolling \\
		$I_3$ & Text/image browsing and review \\
		$I_4$ & Annotation and signature \\
		\bottomrule
	\end{tabular}
\end{table}

A versioned semantic registry decouples task labels from deployed expert identifiers. Based on the collected productivity applications, we employed a combination of user voting and LLM-based summarization to identify the five task semantics presented in Table~\ref{tab:task_taxonomy}. A task may map to one or more compatible experts when sanitized structure cannot reliably distinguish finer-grained behavior modes. This indirection prevents a change in the mobile task taxonomy from silently changing the semantics of an already deployed expert.

\subsection{On-device collection, redaction, and ingestion}
The collector maintains a monotonic time base and samples the accelerometer, gyroscope, and magnetometer at a nominal rate of 100~Hz~\cite{sitova2015hmog,acar2020usable,li2022adaptive,jiang2023mauth,hu2024behavioral}. It records coarse touch start/end timing for the behavior channel and allowlisted Accessibility observations for the context channel, including foreground UI-tree snapshots and structural change notifications. Records are grouped into short, nominally 5~s batches so that the two channels can be causally aligned without using wall-clock time as the primary ordering source.

Before serialization, the client applies a deterministic redaction policy $R_\nu$, where $\nu$ denotes the policy version. Policy updates must be authenticated, version-monotonic, and rollback protected. Production payloads do not contain sensitive information such as package names, Activity names, exact resource identifiers, local node identifiers, screen text, input text, content-description values, window titles, password-node attributes, text lengths, cursor positions, touch coordinates, pressure, contact size, pointer identifiers, and trajectories. Controlled evaluation may retain application provenance in an isolated audit manifest solely to construct application-disjoint splits; provenance is excluded from the production router payload and every model feature matrix.

Let $V_t$ be the Accessibility tree observed at time $t$. The transmitted tree is
\begin{equation}
	\label{eq:redaction}
	\widetilde{V}_t = R_\nu(V_t)
	= \left\{
	\begin{aligned}
		(&\kappa(v), b^{\mathrm{grid}}(v), \mathbf{q}(v), \mathbf{a}(v), d(v),\\
		&{1}_{\mathrm{text}}(v),{1}_{\mathrm{desc}}(v))
	\end{aligned}
	\;\middle|\; v\in V_t
	\right\}.
\end{equation}
Here, $\kappa(v)$ is a coarse framework-level widget family; $b^{\mathrm{grid}}(v)$ is a quantized relative bounding box; $\mathbf{q}(v)$ is a vector of Boolean node states; $\mathbf{a}(v)$ is a coarse supported-action vector; and $d(v)$ is relative tree depth. The two indicators reveal only whether text or a content description is present, not its value or length.

A privacy-policy violation produces a \code{privacy-blocked} state. Any decision window overlapping that state is ineligible for task routing, and a previously observed tree cannot be carried across the violation. Thus, ``no safe context'' is distinguishable from an empty UI and from an all-zero feature vector.

Each batch is serialized, LZ4-compressed, and transmitted over an authenticated encrypted channel. The server enforces independent limits on request, compressed, and decompressed sizes; validates the schema, digest, identifiers, and policy version; atomically stores accepted batches; and quarantines rejected batches. Downstream models read only validated records.

\subsection{Causal task-context representation}
For each retained Accessibility observation $e_i$ and corresponding sanitized tree $\widetilde V_i$, the router constructs a content-free vector
\begin{equation}
	\label{eq:event_representation}
	z_i = \phi(e_i,\widetilde V_i).
\end{equation}
The general representation can include allowlisted structural event statistics, UI node/depth statistics, state and capability ratios, coarse widget-family proportions, normalized geometry, and observation-quality indicators. It excludes text, package and Activity names, resource identifiers, task labels, sensor samples, and touch-behavior features. The final evaluated \code{no\_event} router removes all Accessibility event-type/detail features and uses only sanitized UI-tree snapshots and quality metadata; equivalently, $z_i=\phi(\varnothing,\widetilde V_i)$.

At decision time $t$, the router uses a right-aligned causal window of duration $W$:
\begin{equation}
	\label{eq:causal_window}
	x_t = \operatorname{Agg}\!\left(
	\left\{z_i \mid t-W < t_i \le t\right\}
	\right).
\end{equation}
The aggregation contains mean, dispersion, latest value, and temporal change for snapshot-derived features, together with snapshot count, UI-change magnitude, tree age, carry-forward state, and truncation indicators. Windows never cross session, physical collection-segment, or evaluation-split boundaries; all counters and carried state reset at those boundaries.

If a window contains no new tree, the last safe tree may be carried forward only when it belongs to the same physical segment and its age is at most the configured staleness limit $S$. Otherwise, context is marked unavailable and the router falls back. This rule preserves causality and makes missingness and staleness explicit system semantics.

\subsection{Calibrated Routing, Adaptive Candidate Selection, Normalized Expert Fusion, and Fallback}
\label{sec:routing_and_fusion}

The router emits a calibrated posterior over the five task semantics:
\begin{equation}
	\label{eq:task_posterior}
	p_t(c)=\operatorname{softmax}\!\left(f_\theta(x_t)/\tau\right)_c,
	\qquad c\in\mathcal C,
\end{equation}
where $\mathcal C=\{I_0,\ldots,I_4\}$ and the temperature $\tau>0$ is fitted only on validation data. The deployment manifest fixes the class order, so every decision reports all five probabilities in the same order. Feature selection, $W$, model hyperparameters, calibration, the maximum candidate-set size $K_{\max}$, and the cumulative-mass threshold $p$ are selected using validation data only and are frozen before final testing.

Let $\mathcal E=\{e_1,\ldots,e_{|\mathcal E|}\}$ be the task-expert set, and let
$A\in[0,1]^{|\mathcal C|\times|\mathcal E|}$ be the versioned semantic registry. We require each row of $A$ to be a probability distribution:
\begin{equation}
	\label{eq:registry_constraint}
	A_{c,e}\ge 0,
	\qquad
	\sum_{e\in\mathcal E}A_{c,e}=1
	\quad \forall c\in\mathcal C.
\end{equation}
The induced expert posterior is therefore
\begin{equation}
	\label{eq:expert_prior}
	q_t(e)=\sum_{c\in\mathcal C}p_t(c)A_{c,e},
	\qquad e\in\mathcal E.
\end{equation}
This formulation supports one-to-many semantic mappings without assigning more total probability mass to tasks that happen to map to more experts.

For a valid context window, let $\pi_t$ be a permutation of the expert indices such that
\begin{equation}
	\label{eq:sorted_experts}
	q_t(e_{\pi_t(1)})
	\geq
	q_t(e_{\pi_t(2)})
	\geq
	\cdots
	\geq
	q_t(e_{\pi_t(|\mathcal E|)}).
\end{equation}
The cumulative posterior mass of the top-$k$ experts is
\begin{equation}
	\label{eq:cumulative_expert_mass}
	C_t(k)=
	\sum_{i=1}^{k}q_t(e_{\pi_t(i)}),
	\qquad
	1\leq k\leq K_{\max}.
\end{equation}

Given a maximum candidate-set size $K_{\max}$ and a cumulative-mass threshold
$p\in(0,1]$, the router selects the smallest number of experts whose cumulative posterior mass reaches $p$:
\begin{equation}
	\label{eq:adaptive_candidate_count}
	k_t^{\ast}
	=
	\min
	\left\{
	k\in\{1,\ldots,K_{\max}\}
	\;\middle|\;
	C_t(k)\geq p
	\right\},
\end{equation}
provided that $C_t(K_{\max})\geq p$. The resulting adaptive candidate set is
\begin{equation}
	\label{eq:adaptive_candidate_set}
	\mathcal S_t
	=
	\left\{
	e_{\pi_t(1)},\ldots,e_{\pi_t(k_t^{\ast})}
	\right\}.
\end{equation}

\paragraph{Normalized posterior-weighted expert fusion.}
For an enrolled user \(u\), let \(v_{u,t}(e)\in[0,1]\) denote the
calibrated behavior-only verification score produced by expert \(e\)
from behavior window \(b_t\). For a valid route, ContextAuth
renormalizes the expert posterior over the selected candidate set:
\begin{equation}
	\label{eq:normalized_expert_weight}
	w_t(e)
	=
	\frac{q_t(e)}
	{\sum_{e'\in\mathcal S_t}q_t(e')}
	=
	\frac{q_t(e)}
	{C_t(k_t^\ast)},
	\qquad e\in\mathcal S_t.
\end{equation}
Because a valid route satisfies \(C_t(k_t^\ast)\geq p>0\), the
normalization is well defined and
\begin{equation}
	\label{eq:normalized_weight_sum}
	\sum_{e\in\mathcal S_t}w_t(e)=1.
\end{equation}

The task-conditioned authentication score is then computed as
\begin{equation}
	\label{eq:normalized_expert_fusion}
	F^{\mathrm{task}}_{u,t}
	=
	\sum_{e\in\mathcal S_t}
	w_t(e)v_{u,t}(e)
	=
	\frac{
		\sum_{i=1}^{k_t^\ast}
		q_t\!\left(e_{\pi_t(i)}\right)
		v_{u,t}\!\left(e_{\pi_t(i)}\right)
	}{
		C_t(k_t^\ast)
	}.
\end{equation}

Because the normalized weights form a probability simplex,
\(F^{\mathrm{task}}_{u,t}\) is a convex combination of the selected
expert scores. Consequently,
\begin{equation}
	\label{eq:fusion_score_bounds}
	\min_{e\in\mathcal S_t}v_{u,t}(e)
	\leq
	F^{\mathrm{task}}_{u,t}
	\leq
	\max_{e\in\mathcal S_t}v_{u,t}(e).
\end{equation}
Thus, the score does not decrease merely because the selected experts
cover less than the full posterior mass.

The complete routing decision is
\begin{equation}
	\label{eq:fallback}
	\mathcal R_t=
	\begin{cases}
		\mathcal S_t,
		&
		\operatorname{valid}(x_t)
		\land
		C_t(K_{\max})\geq p,
		\\[4pt]
		\{e_G\},
		&
		\text{otherwise},
	\end{cases}
\end{equation}
where $e_G$ is the global behavior model. Thus, confident router outputs activate only the smallest expert set needed to cover the configured cumulative probability mass, whereas diffuse outputs may activate additional experts up to $K_{\max}$. If the required mass cannot be accumulated within $K_{\max}$ experts, or if the context is missing, stale, policy-blocked, or otherwise invalid, the system falls back to the global model.

The complete window-level authentication score is
\begin{equation}
	\label{eq:final_authentication_score}
	F_{u,t}
	=
	\begin{cases}
		F^{\mathrm{task}}_{u,t},
		&
		\mathcal R_t=\mathcal S_t,
		\\[4pt]
		v_{u,t}(e_G),
		&
		\mathcal R_t=\{e_G\}.
	\end{cases}
\end{equation}

Individual expert outputs are not converted into binary decisions
before fusion. The task-routed score and the global-fallback score use
separately validation-selected operating thresholds:
\begin{equation}
	\label{eq:window_authentication_decision}
	\widehat y_{u,t}
	=
	\begin{cases}
		\mathbf{1}\!\left[
		F^{\mathrm{task}}_{u,t}
		\geq
		\eta_u^{\mathrm{task}}
		\right],
		&
		\mathcal R_t=\mathcal S_t,
		\\[5pt]
		\mathbf{1}\!\left[
		v_{u,t}(e_G)
		\geq
		\eta_u^{G}
		\right],
		&
		\mathcal R_t=\{e_G\},
	\end{cases}
\end{equation}
where \(\widehat y_{u,t}=1\) denotes acceptance of the current operator,
\(\eta_u^{\mathrm{task}}\) is the user-specific threshold for normalized
task-expert fusion, and \(\eta_u^{G}\) is the independently selected
threshold for the global fallback. Both thresholds are selected using
validation data only and are frozen before final test evaluation.

Although the component scores \(v_{u,t}(e)\) are Platt-scaled, we treat
\(F^{\mathrm{task}}_{u,t}\) as a verification score rather than assuming
that it remains a perfectly calibrated posterior probability after
fusion.

The scalar $p$ denotes the cumulative-mass threshold and is distinct from the task posterior $p_t(c)$. The routing policy does not use an entropy term or a separate entropy threshold. Both $K_{\max}$ and $p$ are jointly selected on validation data in Section~\ref{sec:routing_threshold_selection}.

\subsection{Training, temporal decisions, and auditability}
Router and authenticator supervision are separated. The router is trained only from $x_t$ and controlled-session task labels. Each expert is trained only from behavior windows $b_t$ using an identity-discriminative objective; other users performing the same task provide impostor or contrastive examples. Normalization statistics, model architecture, regularization, early stopping, score calibration, routing thresholds, and authentication thresholds are selected on training and validation data and frozen before final testing.

Before expert inference, the behavior channel checks monotonic timestamps, sensor-channel completeness, valid sampling coverage, non-finite values, abnormal intervals, and long gaps. Invalid windows are marked unavailable rather than converted into ordinary samples through unconstrained interpolation or zero filling. The system aligns valid sensor streams on monotonic time and constructs causal behavior windows corresponding to the routing windows.

A validation-selected temporal policy converts window probabilities into session-level actions. Candidate policies include immediate per-window rejection, an $r$-of-$n$ rule, and an exponentially weighted rejection statistic. Reporting both window- and session-level outcomes exposes the trade-off among FAR, FRR, and takeover-detection delay.

\section{Evaluation}
\label{sec:evaluation}

\subsection{Evaluation Scope}

The evaluation addresses seven research questions. \textbf{RQ1: Context abstraction.} Does sanitized UI structure distinguish interaction semantics beyond application identity? \textbf{RQ2: Router selection.} Which past-only window length and classifier family should be selected using validation data only? \textbf{RQ3: Routing effectiveness and robustness.} How accurately and reliably does the frozen router operate on held-out data, considering calibration, class-wise errors, top-$k$ candidate coverage, missing UI snapshots, and feature-group redundancy? \textbf{RQ4: Authentication effectiveness.} Which behavior-only model and window length provide the strongest CA configuration, and how does ContextAuth compare with application-conditioned and global authenticators at the window and event levels? \textbf{RQ5: Routing sensitivity.} What is the downstream authentication cost of incorrect routing, and which cumulative-mass threshold and maximum candidate-set size best balance authentication error and routing cost? \textbf{RQ6: Adversarial robustness.} How resilient is ContextAuth to random imitation, observational imitation, and victim-specific behavior-channel replay? \textbf{RQ7: System efficiency.} What client-side resource overhead and server-side computation, storage, training, and inference costs does ContextAuth introduce? RQ1--RQ3 characterize the router as an intermediate system component, whereas RQ4--RQ7 evaluate its downstream authentication benefit, security robustness, and deployment cost.

\begin{figure}[t]
	\centering
	\begin{minipage}[t]{0.235\textwidth}
		\centering
		\includegraphics[width=\linewidth]{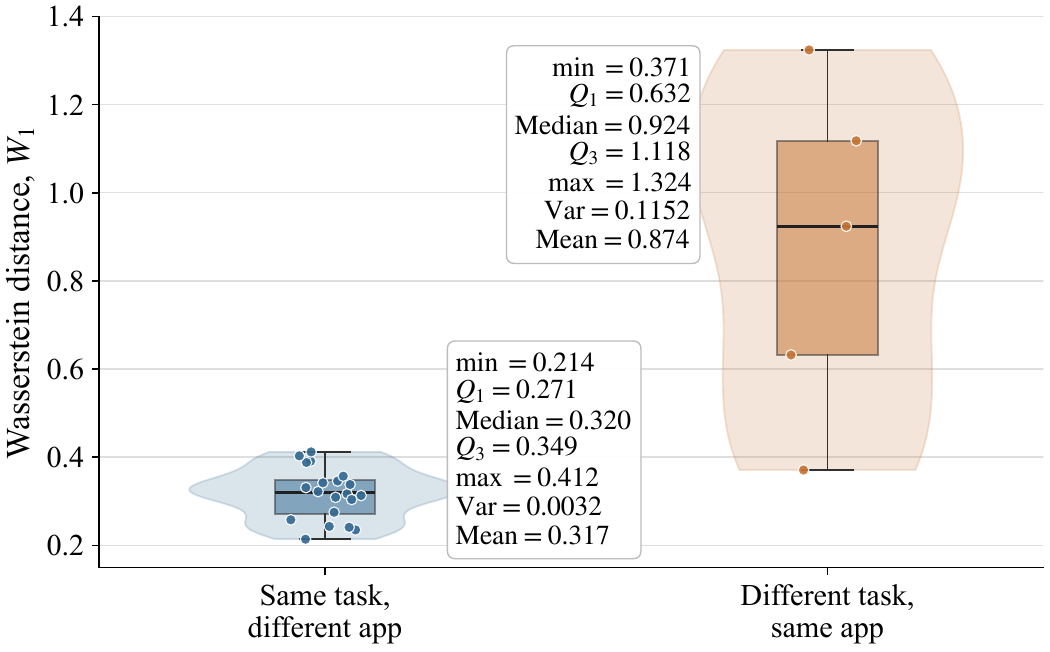}
		{\small (a) Cross-application structural distance.}
	\end{minipage}\hfill
	\begin{minipage}[t]{0.235\textwidth}
		\centering
		\includegraphics[width=\linewidth]{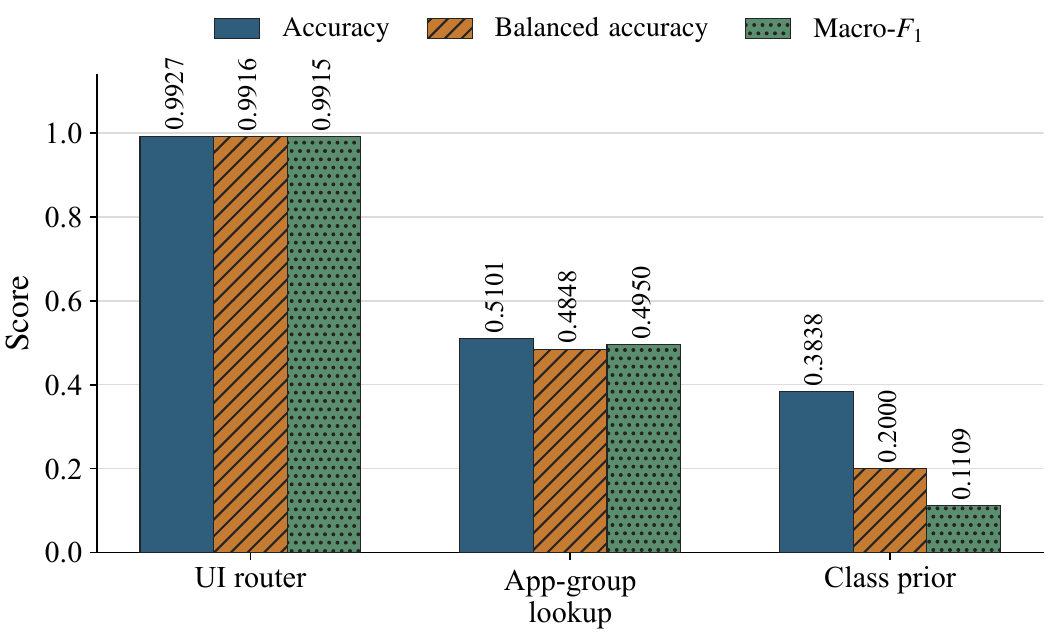}
		{\small (b) Context performance.}
	\end{minipage}
	\caption{Sanitized UI structure as routing context.}
	\label{fig:context_evidence}
\end{figure}

\subsection{Datasets, Splits, and Methodology}
\label{sec:router_methodology}

\paragraph{Router data collection.}
Router supervision uses controlled single-scenario sessions, each containing exactly one of the five interaction semantics in Table~\ref{tab:task_taxonomy}; stable-interval observations inherit the session label. One expert (the author) collected 33.2~h over consecutive days from 27 feature-rich Android 16 applications, each supporting at least four semantics. Fixed OS settings stabilized interfaces; labeling required expertise.

\paragraph{Continuous-authentication data collection.}
End-to-end evaluation uses in-the-wild data from 32 participants using the collection application across at least 10 device models, with modest OS/application-version variation to test robustness. Context was sanitized on-device before transmission and stored only on the enterprise LAN. The controlled corpus evaluates the router; the participant corpus is reserved for behavior-only and routed continuous-authentication experiments.

\paragraph{Data partitioning and preprocessing.}
After availability checks, timestamp alignment, schema validation, and Section~\ref{sec:design} preprocessing, each session's first/last 5~s are removed to exclude transitions. The remainder is split 6:2:2 into training, validation, and test sets with session- and application-level isolation.

Per split, 50\%-overlapping windows are extracted per physical segment~\cite{hu2024behavioral,shao2025know,chauhan2020contauth,xu2017gait,lu2014unobtrusive}. Windows cross no session or application boundary, and all segment windows remain in one split. Test data are excluded from feature selection, window configuration, model selection, calibration, or threshold tuning.

\paragraph{Evaluation metrics.}
Router metrics are accuracy, balanced accuracy, macro-$F_1$, worst-class recall, expected calibration error (ECE), and per-class precision, recall, and $F_1$. Candidate routing uses top-$k$ macro recall, top-$k$ accuracy, and fan-out; missing-UI-context robustness uses context coverage, conditional/unconditional macro-$F_1$, and worst-class recall.

Window/event-level authentication metrics are false acceptance/rejection rates (FAR/FRR), equal error rate (EER), area under the ROC curve (AUC), misses/false alarms per hour, detection time, and expert activation rate~\cite{li2024mbbfauth,li2022adaptive,lin2017cardiac,frank2012touchalytics,mare2014zebra}. Deployment metrics are model size, training time, inference latency, bandwidth, CPU utilization, memory usage, and battery drain.

\begin{table}[t]
	\centering
	\small
	\caption{Validation results for past-only window length.}
	\label{tab:window_selection}
	\begin{tabular}{@{}ccc@{}}
			\toprule
			\textbf{$W$ (s)} & \textbf{Val. macro-$F_1$} & \textbf{60-s block SE} \\
			\midrule
			1  & 0.9789 & 0.0115 \\
			2  & 0.9788 & 0.0126 \\
			3  & 0.9707 & 0.0151 \\
			\textbf{5}  & \textbf{0.9937} & \textbf{0.0062} \\
			10 & 0.9842 & 0.0110 \\
			15 & 0.9817 & 0.0134 \\
			20 & 0.9850 & 0.0114 \\
			30 & 0.9902 & 0.0108 \\
			\bottomrule
		\end{tabular}
\end{table}

\paragraph{One-class authentication pipeline.}
Following Section~\ref{sec:ca-model-and-window-selection}, we train one global one-class TCN--SVDD model and five task-specific experts per user. Tri-axial accelerometer, gyroscope, and magnetometer data in the native Android device frame form nine channels. Monotonic timestamps align streams to a common \(100~\mathrm{Hz}\) grid; short gaps are linearly interpolated, while long-gap sequences are split or discarded.

Preprocessing and windowing operate independently per session--application pair. Streams are segmented into \(1~\mathrm{s}\) windows at a \(0.5~\mathrm{s}\) stride without crossing session or application boundaries. Channel-wise \(z\)-score means and standard deviations are estimated only from genuine-user training data.

The encoder has five causal dilated residual blocks (width \(32\); dilations \((1,2,4,8,16)\)), each containing two kernel-\(3\) temporal convolutions. A final-step projection yields a \(32\)-dimensional embedding. For each user and model, the Deep-SVDD center \(c\) is initialized as the mean genuine-training embedding and fixed during optimization. For user \(u\), expert \(e\), and behavior window \(b_t\),
\begin{equation}
	\label{eq:raw_expert_score}
	s_{u,t}(e)
	=
	-\left\lVert
	f_{\theta_{u,e}}(b_t)-c_{u,e}
	\right\rVert_2^2.
\end{equation}
Larger scores indicate embeddings closer to the genuine-user center.

Before fusion, a validation-fitted Platt calibrator maps each user--expert score to \([0,1]\):
\begin{equation}
	\label{eq:platt_expert_score}
	v_{u,t}(e)
	=
	\sigma\!\left(
	\alpha_{u,e}s_{u,t}(e)+\beta_{u,e}
	\right),
	\qquad
	\sigma(z)=\frac{1}{1+\exp(-z)}.
\end{equation}
The global model \(e_G\) is calibrated identically.

Impostor samples are not used to learn \(\theta_{u,e}\) or \(c_{u,e}\); other-user data enter only the balanced validation set for fitting \(\alpha_{u,e}\), \(\beta_{u,e}\), and operating thresholds. Expert outputs remain continuous until fusion. Task-routed scores use the normalized posterior-weighted rule in Equation~\eqref{eq:normalized_expert_fusion}; \(\eta_u^{\mathrm{task}}\) is selected from fused validation scores, while the global fallback uses an independently selected \(\eta_u^G\). All calibration/routing parameters and decision thresholds are frozen before final testing.

Each TCN--SVDD model has 29,824 trainable parameters; one global model plus five experts totals 178,944.

\begin{table}[t]
	\centering
	\scriptsize
	\caption{Router model comparison.}
	\label{tab:router_model_selection}
	\setlength{\tabcolsep}{5pt}
	\renewcommand{\arraystretch}{1.05}
	\begin{tabular}{@{}lcccr@{}}
		\toprule
		\textbf{Model} &
		\makecell{\textbf{Val.}\\\textbf{macro-$F_1$}} &
		\makecell{\textbf{Test}\\\textbf{macro-$F_1$}} &
		\makecell{\textbf{P95}\\\textbf{latency} }&
		\textbf{Size} \\
		\midrule
		Logistic regression
		& 0.9856 & 0.9829 & 0.213\,ms & 20,149\,B \\
		
		\textbf{HistGradientBoosting}
		& \textbf{0.9937}
		& \textbf{0.9915}
		& \textbf{5.316\,ms}
		& \textbf{782,711\,B} \\
		
		Random forest
		& 0.9884 & 0.9878 & 8.283\,ms & 2,050,430\,B \\
		
		Extra trees
		& 0.9878 & 0.9878 & 8.192\,ms & 3,966,973\,B \\
		
		Tiny MLP
		& 0.9791 & 0.9807 & 0.179\,ms & 128,955\,B \\
		\bottomrule
	\end{tabular}
\end{table}

\subsection{Evaluating Sanitized UI as Routing Context}
\label{sec:context_gap_eval}

\paragraph{Task consistency across applications.}
We compare distances between sanitized UI representations for semantically matched and mismatched interactions. Across 25 same-task/different-application comparisons, the Wasserstein distance has a mean of $0.317$, a median of $0.320$, and a sample variance of $0.0032$. Across 32 different-task/same-application comparisons, the corresponding values are $0.874$, $0.924$, and $0.1152$; the variance is approximately $36\times$ larger. Figure~\ref{fig:context_evidence}(a) shows the individual comparisons. These descriptive results indicate that UI structure can remain similar for the same interaction across applications while differing substantially across interactions within one application.

\paragraph{Gain over coarse context baselines.}
On the same held-out split, the sanitized UI router attains an accuracy of $0.9927$, a balanced accuracy of $0.9916$, and a macro-$F_1$ of $0.9915$. Application-group lookup obtains $0.5101$, $0.4848$, and $0.4950$, respectively; the class-prior baseline obtains $0.3838$, $0.2000$, and $0.1109$. Relative to application-group lookup, the UI router improves balanced accuracy by $50.68$ percentage points and macro-$F_1$ by $49.65$ percentage points. Figure~\ref{fig:context_evidence}(b) therefore demonstrates that the routing signal encoded in the UI representation is substantially more predictive than either class-frequency priors or a coarse application-group-to-interaction-semantic mapping, indicating that it more faithfully captures the underlying semantics of user interactions.

\begin{figure}[t]
	\centering
	\begin{minipage}[t]{0.265\textwidth}
		\centering
		\includegraphics[width=\linewidth]{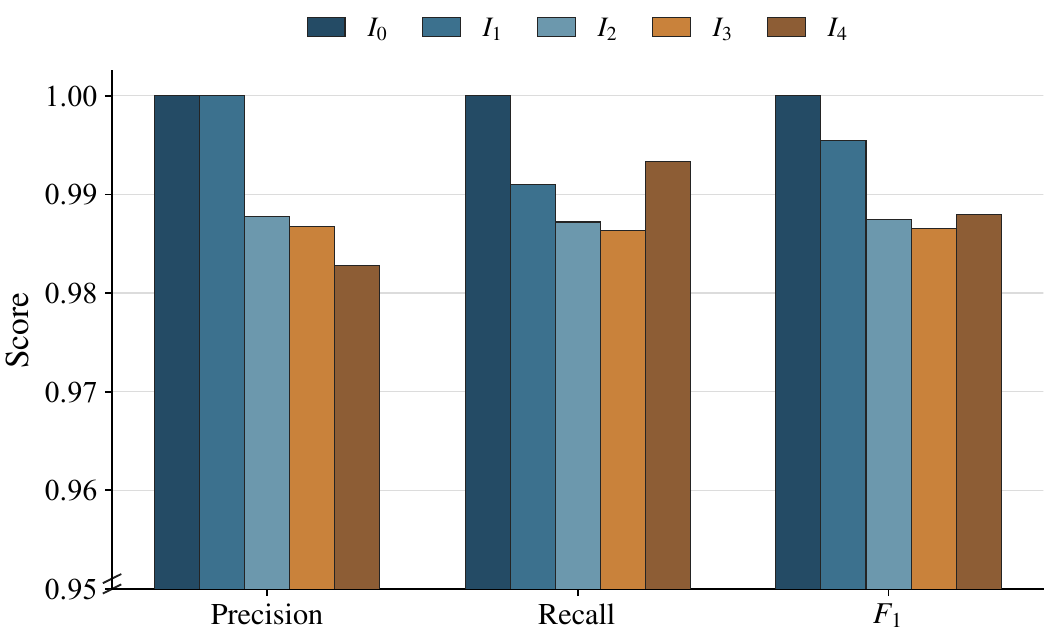}
		{\small (a) Per-class metrics.}
	\end{minipage}\hfill
	\begin{minipage}[t]{0.205\textwidth}
		\centering
		\includegraphics[width=\linewidth]{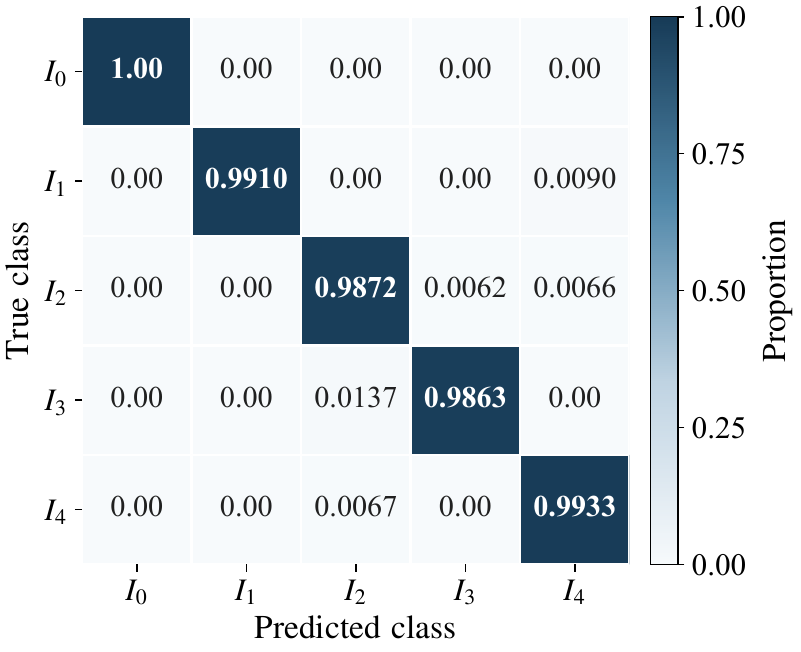}
		{\small (b) Confusion matrix.}
	\end{minipage}
	\caption{Held-out router performance.}
	\label{fig:router_performance}
\end{figure}

\subsection{Selecting the Routing Configuration}
\label{sec:router_selection}

\paragraph{Past-only window length.}
Using validation data only, we sweep right-aligned windows ranging from $1$ to $30\,\mathrm{s}$. Table~\ref{tab:window_selection} shows that the $5\,\mathrm{s}$ window achieves the highest validation macro-$F_1$ ($0.9937$) and the smallest reported standard error over $60\,\mathrm{s}$ blocks ($0.0062$). The $30\,\mathrm{s}$ window is the closest alternative ($0.9902$), but it requires a longer warm-up period, adapts more slowly after interaction transitions, and yields fewer evaluable windows. We therefore fix $W=5\,\mathrm{s}$ before final testing.

\paragraph{Classifier family.}
We compare logistic regression, histogram-based gradient boosting, random forests, extremely randomized trees, and a small multilayer perceptron. Table~\ref{tab:router_model_selection} reports validation and test macro-$F_1$, batch-1 P95 inference latency, and serialized model size. Selection uses validation macro-$F_1$ only. HistGradientBoosting achieves the highest validation macro-$F_1$ ($0.9937$), with a reported test macro-$F_1$ of $0.9915$, P95 latency of $5.316$~ms, and serialized size of 782,711 bytes ($\approx0.75$~MiB). Random forests and extremely randomized trees obtain nearly identical test macro-$F_1$ but incur higher latency and larger artifacts. Logistic regression and the tiny MLP are faster but less accurate on validation data. The small differences among tree-based models suggest that the sanitized representation, rather than a specialized classifier architecture, contributes most of the routing signal.

\subsection{Held-Out Routing Performance}
\label{sec:router_effectiveness}

\paragraph{Per-class performance.}
Across the five interactions, precision ranges from $0.9828$ to $1.0000$, and recall ranges from $0.9863$ to $1.0000$. Figure~\ref{fig:router_performance}(a) reports precision, recall, and $F_1$ in the fixed deployment order $I_0$--$I_4$.
\paragraph{Error concentration.}
The row-normalized confusion matrix in Figure~\ref{fig:router_performance}(b) shows that the remaining errors are sparse and concentrated among a small number of interaction pairs. Specifically, the largest off-diagonal entry is $I_3\!\rightarrow\!I_2$ at $1.37\%$, followed by $I_4\!\rightarrow\!I_2$ at $0.67\%$. The bidirectional confusion between $I_2$ and $I_3$, as well as between $I_2$ and $I_4$, is also limited, with $I_2\!\rightarrow\!I_3$ at $0.62\%$ and $I_2\!\rightarrow\!I_4$ at $0.66\%$. In addition, $0.90\%$ of the $I_1$ examples are assigned to $I_4$. All $I_0$ examples are classified correctly, and all remaining off-diagonal entries are zero at the reported precision. This localized error structure motivates candidate-set routing rather than treating every top-1 misclassification as an unrecoverable expert-selection failure.

\begin{table}[t]
	\centering
	\small
	\caption{Top-$k$ candidate coverage. }
	\label{tab:router_top_k}
	\resizebox{\columnwidth}{!}{%
		\begin{tabular}{@{}lccccc@{}}
			\toprule
			\textbf{$k$} & \textbf{Fan-out} & \makecell{\textbf{Val.}\\\textbf{macro recall}} &
			\makecell{\textbf{Val.}\\\textbf{60-s interval}} &
			\makecell{\textbf{Test}\\\textbf{macro recall}} &
			\makecell{\textbf{Test}\\\textbf{top-$k$ accuracy}} \\
			\midrule
			1 & $20\%$ & 0.9937 & $[0.9854,1.0000]$ & 0.9861 & 0.9915 \\
			2 & $40\%$ & 0.9982 & $[0.9946,1.0000]$ & 0.9935 & 0.9970 \\
			3 & $60\%$ & 0.9998 & $[0.9979,1.0000]$ & 0.9966 & 0.9981 \\
			4 & $80\%$ & 1.0000 & $[1.0000,1.0000]$ & 1.0000 & 1.0000 \\
			5 & $100\%$ & 1.0000 & $[1.0000,1.0000]$ & 1.0000 & 1.0000 \\
			\bottomrule
		\end{tabular}%
	}
\end{table}

\subsection{Top-$k$ Routing Strategy and Candidate Coverage}
\label{sec:top-k_strategy}

\paragraph{Rank-based coverage analysis.}
We use fixed top-$k$ candidate sets only to characterize the ranking quality of the frozen router. For each input, this diagnostic analysis retains exactly the $k$ experts with the highest routing probabilities. Because the prototype contains five task experts, the nominal fan-out reported in Table~\ref{tab:router_top_k} is $k/5$. 

At $k=1$, the validation macro Recall@$1$ is $99.37\%$, corresponding to a macro-averaged class-wise miss rate of $0.63\%$. On the test set, the macro Recall@$1$ is $98.61\%$, while the top-1 routing accuracy is $99.15\%$, corresponding to a sample-level misrouting rate of $0.85\%$.

Increasing the fixed candidate-set size raises test top-$k$ accuracy from $99.15\%$ at $k=1$ to $99.70\%$ at $k=2$, $99.81\%$ at $k=3$, and $100.00\%$ at $k=4$. The corresponding test macro recall reaches $0.9966$ at $k=3$ and $1.0000$ at $k=4$. Thus, the ground-truth expert is ranked fourth for only a small fraction of test samples.

Although $k=4$ is the smallest fixed candidate-set size that achieves complete candidate coverage at the reported precision, this observation alone does not determine the deployed value of $K_{\max}$. Complete fixed-set coverage must be balanced against downstream authentication error and the cost of evaluating additional experts. We therefore use Table~\ref{tab:router_top_k} only as a rank-based coverage analysis and jointly select $K_{\max}$ and $p$ using validation-set authentication performance in Section~\ref{sec:routing_threshold_selection}.

\subsection{UI Missing-Context Robustness}
\label{sec:router_robustness}

We synthetically discard $10\%$, $30\%$, and $50\%$ of UI snapshots and separate performance on windows with available context from performance over all windows. Table~\ref{tab:ui_snapshot_dropout} shows that coverage decreases from $0.9996$ at $10\%$ dropout to $0.9657$ at $50\%$ dropout. Conditional macro-$F_1$ remains $0.9879$, $0.9868$, and $0.9754$, whereas unconditional macro-$F_1$ decreases from $0.9879$ to $0.9721$. Worst-class recall decreases from $0.9762$ to $0.9233$. The dominant degradation is therefore loss of context availability rather than a collapse in classification quality on retained windows. In the complete system, unavailable context invokes the global authenticator.

\begin{table}[t]
	\centering
	\small
	\caption{UI-snapshot dropout robustness.}
	\label{tab:ui_snapshot_dropout}
	\resizebox{\columnwidth}{!}{%
		\begin{tabular}{@{}rcccc@{}}
			\toprule
			\textbf{Dropout} & \textbf{Coverage} & \textbf{Cond. macro-$F_1$} & \textbf{Uncond. macro-$F_1$} & \textbf{Worst recall} \\
			\midrule
			$0\%$ & 1.0000 & 0.9915 & 0.9915 & 0.9863 \\
			$10\%$ & 0.9996 & 0.9879 & 0.9879 & 0.9762 \\
			$30\%$ & 0.9911 & 0.9868 & 0.9866 & 0.9699 \\
			$50\%$ & 0.9657 & 0.9754 & 0.9721 & 0.9233 \\
			\bottomrule
		\end{tabular}%
	}
\end{table}

\begin{table}[t]
	\centering
	\scriptsize
	\setlength{\tabcolsep}{3.5pt}
	\renewcommand{\arraystretch}{0.95}
	\caption{Average validation EER (\%) and AUC (\%) under different window lengths.}
	\label{tab:average_window_performance}
	
	\begin{tabular}{@{}ccccccccc@{}}
		\toprule
		& \multicolumn{2}{c}{\textbf{1\,s}}
		& \multicolumn{2}{c}{2\,s}
		& \multicolumn{2}{c}{3\,s}
		& \multicolumn{2}{c}{5\,s} \\
		\cmidrule(lr){2-3}
		\cmidrule(lr){4-5}
		\cmidrule(lr){6-7}
		\cmidrule(lr){8-9}
		
		\textbf{Model}
		& \textbf{EER$\downarrow$} & \textbf{AUC$\uparrow$}
		& \textbf{EER$\downarrow$} & \textbf{AUC$\uparrow$}
		& \textbf{EER$\downarrow$} & \textbf{AUC$\uparrow$}
		& \textbf{EER$\downarrow$} & \textbf{AUC$\uparrow$} \\
		\midrule
		
		AE
		& \textbf{5.41} & \textbf{98.32}
		& 6.20 & 97.86
		& 6.75 & 97.71
		& 8.06 & 97.78 \\
		
		VAE
		& \textbf{6.27} & \textbf{98.24}
		& 8.08 & 97.67
		& 7.15 & 97.87
		& 8.36 & 97.80 \\
		
		WAE--MMD
		& \textbf{6.52} & \textbf{97.46}
		& 7.95 & 97.23
		& 7.15 & 97.96
		& 7.71 & 98.09 \\
		
		Siamese-1C
		& \textbf{10.02} & \textbf{96.92}
		& 27.29 & 70.42
		& 17.26 & 78.85
		& 11.96 & 89.79 \\
		
		\textbf{TCN--SVDD}
		& \textbf{3.23} & \textbf{99.16}
		& \textbf{3.44} & \textbf{98.82}
		& \textbf{3.35} & \textbf{98.71}
		& \textbf{3.56} & \textbf{98.55} \\
		\bottomrule
	\end{tabular}
\end{table}

\begin{figure*}[t]
	\centering
	
	\begin{minipage}[t]{0.32\textwidth}
		\centering
		\includegraphics[width=\linewidth]
		{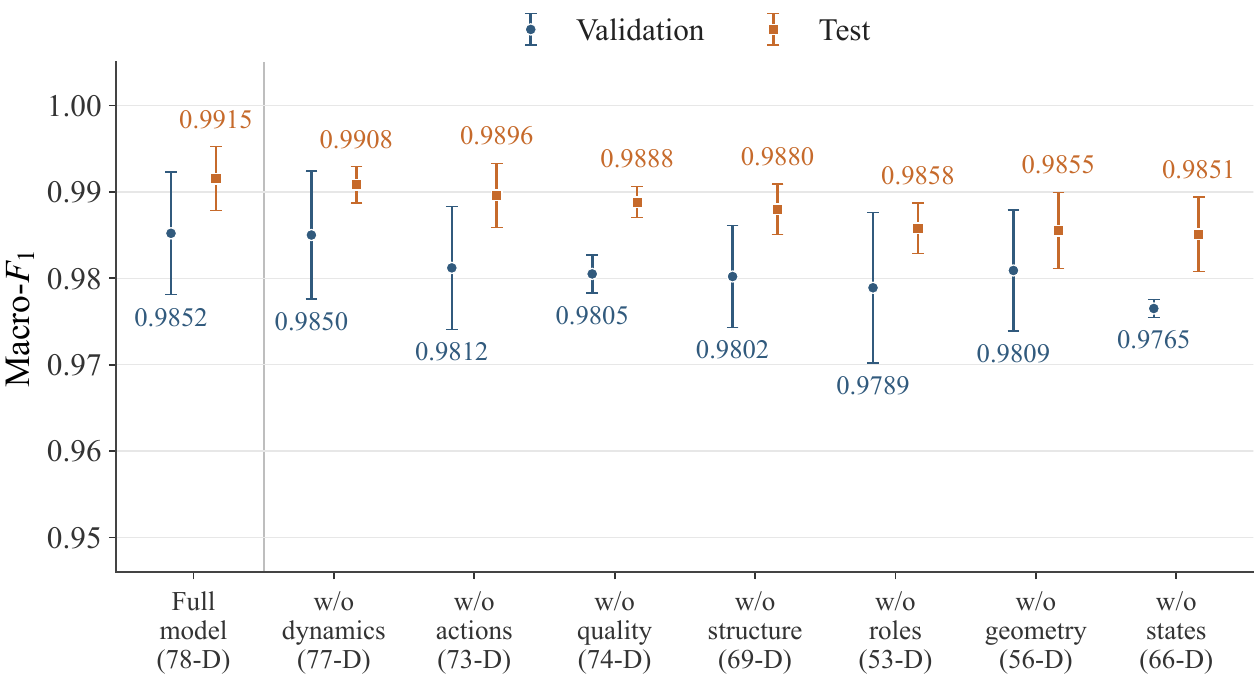}
		\subcaption{Leave-one-group-out ablation.}
		\label{fig:ablation_leave_one_out}
	\end{minipage}
	\hfill
	\begin{minipage}[t]{0.32\textwidth}
		\centering
		\includegraphics[width=\linewidth]
		{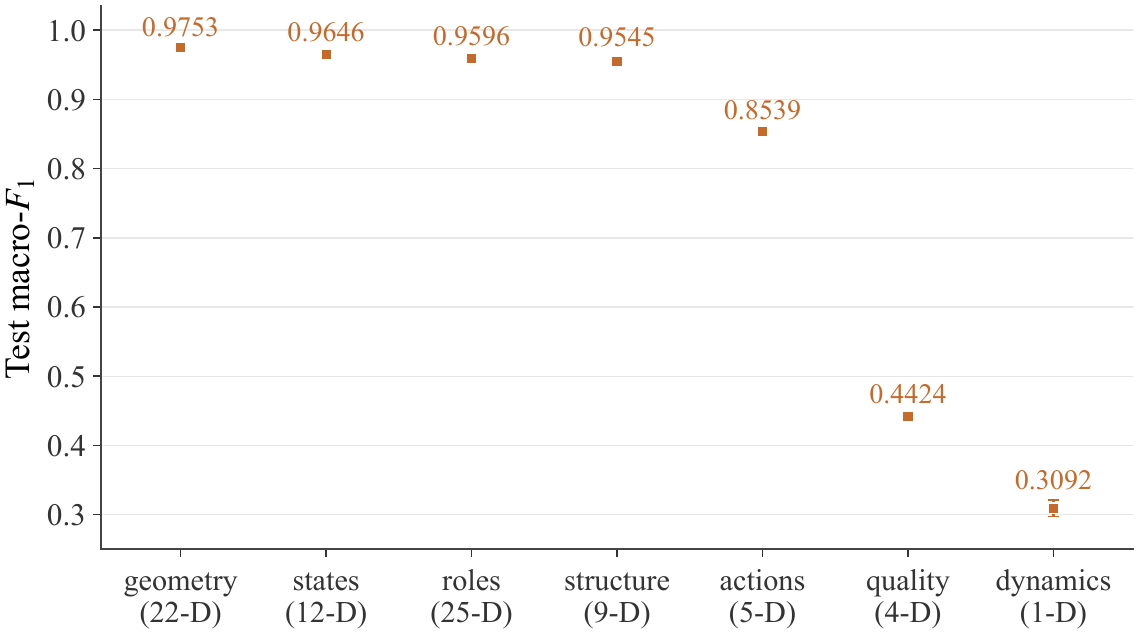}
		\subcaption{Single-group routing performance.}
		\label{fig:ablation_single_group}
	\end{minipage}
	\hfill
	\begin{minipage}[t]{0.32\textwidth}
		\centering
		\includegraphics[width=\linewidth]
		{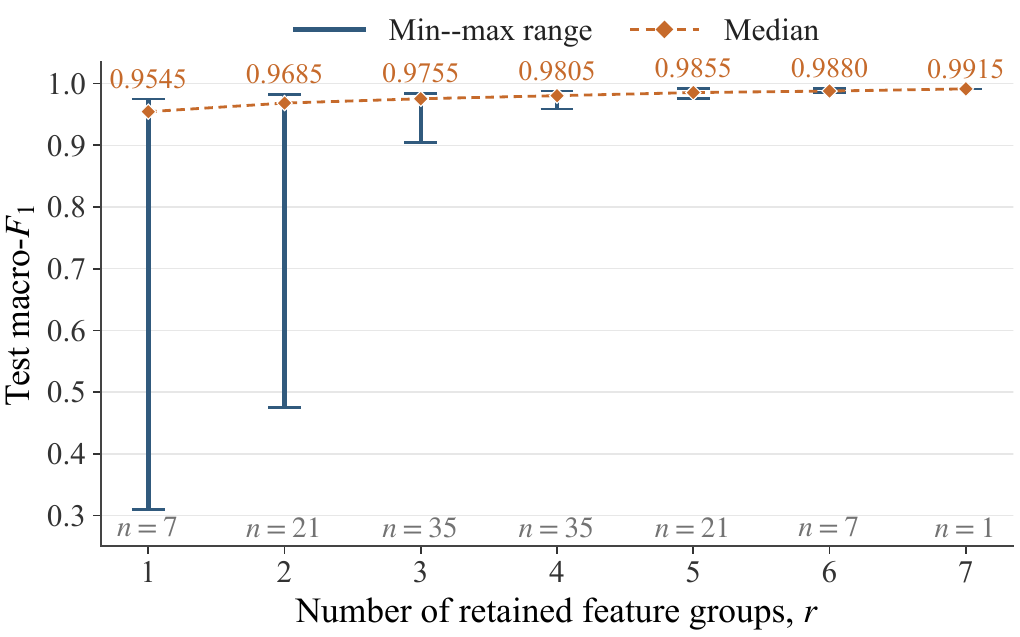}
		\subcaption{Performance across all non-empty feature-group subsets.}
		\label{fig:ablation_subset_grid}
	\end{minipage}
	
	\caption{Feature-group ablation results.}
	\label{fig:router_ablation}
\end{figure*}

\subsection{Exhaustive Feature-Group Ablation}
\label{sec:router_exhaustive_ablation}

\paragraph{Removal analysis of the frozen representation.}
The frozen \texttt{no\_event} representation contains 78 dimensions and excludes Accessibility event-type/detail features, identifiers, application provenance, exact class and resource identifiers, textual content, touch behavior, and sensor measurements.

Table~\ref{tab:router_78_summary_dimensions} in the Appendix details the seven feature groups. Retaining $r$ groups yields $\binom{7}{r}$ configurations. For $r=1,\ldots,7$, the corresponding numbers of configurations are $7$, $21$, $35$, $35$, $21$, $7$, and $1$, producing 127 non-empty subsets and 381 variant--seed runs over three random seeds.

\paragraph{Marginal contribution under leave-one-group-out removal.}
The full 78-D representation achieves a validation macro-$F_1$ of $0.9852\pm0.0071$ and a test macro-$F_1$ of $0.9915\pm0.0037$. Figure~\ref{fig:ablation_leave_one_out} compares this representation against all seven leave-one-group-out variants. Removing state features results in the largest decrease in test performance ($0.64$ percentage points), followed by geometry ($0.60$ percentage points) and roles ($0.57$ percentage points). Overall, the full 78-D representation delivers the strongest performance, while the limited degradation across the ablated variants indicates substantial robustness to partial feature unavailability, with the model retaining competitive performance even when an entire feature group is missing.

\paragraph{Single-group sufficiency.}
Figure~\ref{fig:ablation_single_group} evaluates each feature group in isolation. Geometry retains the strongest standalone discriminative signal, with test macro-$F_1$ of $0.9753\pm0.0000$, followed by states ($0.9646\pm0.0033$), roles ($0.9596\pm0.0031$), and structure ($0.9545\pm0.0055$). Using actions alone reduces performance to $0.8539\pm0.0014$; quality ($0.4424\pm0.0027$) and dynamics ($0.3092\pm0.0119$) cannot reproduce the performance of the full representation. These findings characterize sufficiency at the group level and do not establish the causal importance of any individual feature within a group.

\paragraph{Performance across retained-group counts.}
Figure~\ref{fig:ablation_subset_grid} summarizes all 127 non-empty subsets by the number of retained groups. Median test macro-$F_1$ increases monotonically from $0.9545$ with one retained group to $0.9915$ with all seven groups. The lower envelope rises more sharply, from $0.3092$ with one group to $0.9589$ with four groups and $0.9759$ with five, indicating that additional groups reduce the risk of weak feature combinations. The highest observed test score is $0.9926$ for both five- and six-group configurations, slightly above the full representation. Because all configurations are inspected on the same fixed test split, these maxima are descriptive and must not be treated as model-selection evidence. The narrowing performance distribution and diminishing median gains beyond four groups jointly indicate both complementarity and substantial redundancy among the sanitized feature groups.

\begin{figure}[t]
	\centering
	\includegraphics[width=\linewidth]{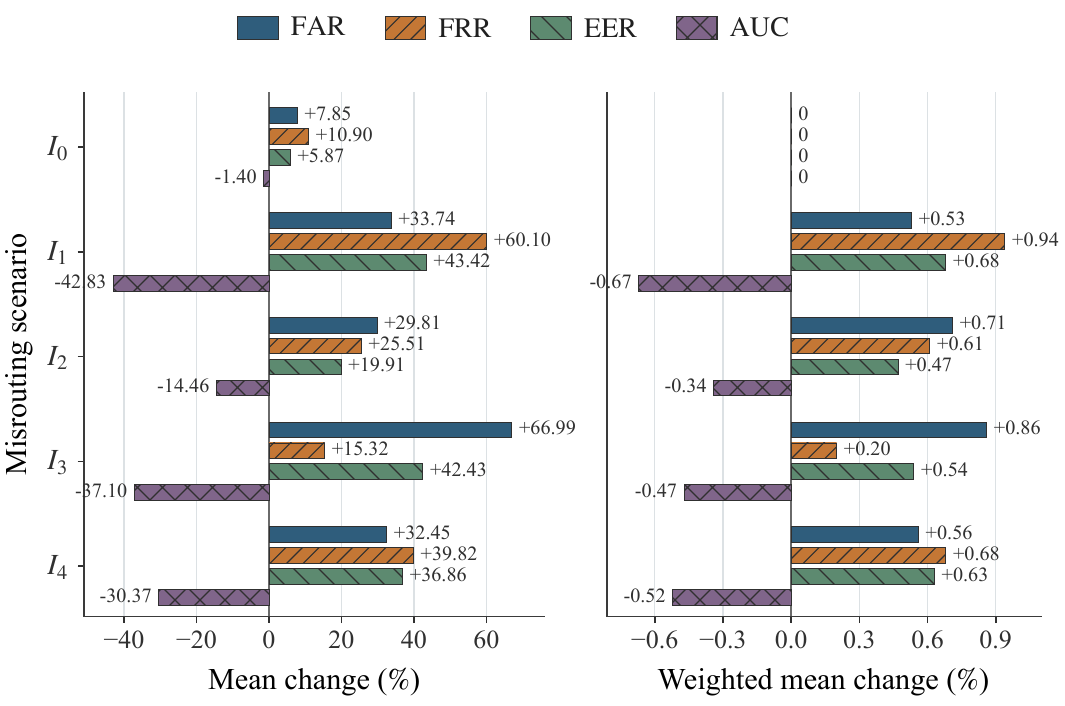}
	\caption{Impact of misrouting on authentication.}
	\label{fig:false_router_impact}
\end{figure}

\begin{figure}[t]
	\centering
	\includegraphics[width=\linewidth]{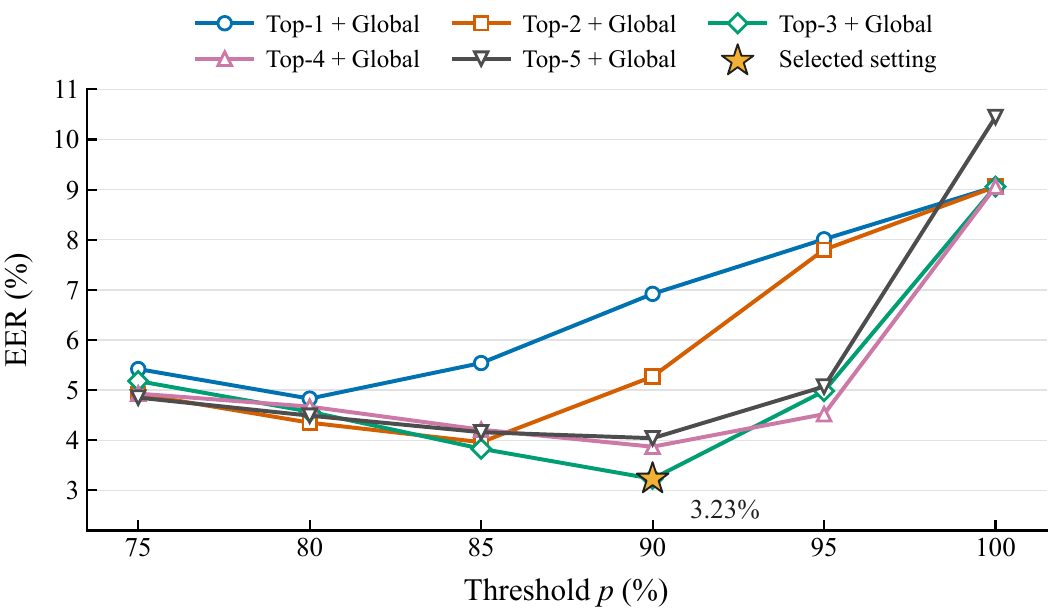}
	\caption{Threshold selection}
	\label{fig:threshold_selection}
\end{figure}

\subsection{CA Model and Window Selection}
\label{sec:ca-model-and-window-selection}

We select the behavioral model and its input-window length using validation data only. Table~\ref{tab:average_window_performance} compares five model families across window lengths ranging from $1$ to $5\,\mathrm{s}$. TCN--SVDD achieves the lowest EER at every evaluated window length. With a $1\,\mathrm{s}$ window, it attains an average validation EER of $3.23\%$ and an AUC of $99.16\%$. Extending the window to $5\,\mathrm{s}$ increases the EER by $0.33$ percentage points, decreases the AUC by $0.61$ percentage points, and delays the availability of authentication evidence. Therefore, in all subsequent experiments, we adopt TCN--SVDD as the unified architecture for all models, keep their parameter counts consistent, and fix the behavioral window length at $1\,\mathrm{s}$. This behavioral window is distinct from the past-only $5\,\mathrm{s}$ UI window used by the context router. Score calibration and operating thresholds are selected using validation data and fixed before evaluation on the test set.

\begin{table*}[t]
	\centering
	\caption{Comparison of window-level and event-level performance for different models.
		Event-level results are obtained by applying $y$-of-$x$ voting over a 5\,s aggregation window.
		$\downarrow$ indicates lower is better and $\uparrow$ indicates higher is better.}
	\label{tab:model_comparison}
	
	\setlength{\tabcolsep}{4.5pt}
	\renewcommand{\arraystretch}{1.15}
	
	\resizebox{\textwidth}{!}{%
		\begin{tabular}{cccccccccc}
			\toprule
			\textbf{Model}
			& \textbf{Evaluation Level}
			& \makecell{\textbf{FAR}\\(\%) $\downarrow$}
			& \makecell{\textbf{FRR}\\(\%) $\downarrow$}
			& \makecell{\textbf{EER}\\(\%) $\downarrow$}
			& \makecell{\textbf{AUC}\\(\%) $\uparrow$}
			& \makecell{\textbf{Misses}\\(/h) $\downarrow$}
			& \makecell{\textbf{False Alarms}\\(/h) $\downarrow$}
			& \makecell{\textbf{Detection Time}\\(s) $\downarrow$}
			& \makecell{\textbf{Expert Activation}\\(\%) $\uparrow$} \\
			\midrule
			
			\multirow{2}{*}{Oracle Task Routing}
			& Window
			& \textbf{3.64}
			& \textbf{3.07}
			& \textbf{3.48}
			& \textbf{97.97}
			& \textbf{261.92}
			& \textbf{220.90}
			& \textbf{1.06}
			& \multirow{2}{*}{\textbf{100.00}} \\
			
			& Event
			& \textbf{1.75}
			& \textbf{1.63}
			& \textbf{1.68}
			& \textbf{--}
			& \textbf{12.58}
			& \textbf{11.72}
			& \textbf{5.12}
			& \\
			\midrule
			
			\multirow{2}{*}{ContextAuth}
			& Window
			& 3.73
			& 3.15
			& 3.56
			& 97.90
			& 268.56
			& 226.80
			& \textbf{1.06}
			& \multirow{2}{*}{99.73} \\
			
			& Event
			& 1.84
			& 1.71
			& 1.76
			& --
			& 13.25
			& 12.31
			& \textbf{5.12}
			& \\
			\midrule
			
			\multirow{2}{*}{App Model}
			& Window
			& 6.28
			& 14.36
			& 8.86
			& 97.96
			& 452.16
			& 1033.92
			& 1.118
			& \multirow{2}{*}{--} \\
			
			& Event
			& 4.34
			& 13.85
			& 6.97
			& --
			& 31.25
			& 99.72
			& 5.33
			& \\
			\midrule
			
			\multirow{2}{*}{Global Model}
			& Window
			& 9.23
			& 8.77
			& 9.06
			& 93.45
			& 664.56
			& 631.44
			& 1.13
			& \multirow{2}{*}{--} \\
			
			& Event
			& 3.99
			& 3.18
			& 3.47
			& --
			& 28.71
			& 22.90
			& 5.32
			& \\
			\midrule
			
			\multirow{2}{*}{%
				\makecell[c]{Random Expert\\under Same Route}%
			}
			& Window
			& 30.97
			& 27.33
			& 27.24
			& 77.78
			& 2229.99
			& 1967.91
			& 1.48
			& \multirow{2}{*}{99.73} \\
			
			& Event
			& 29.08
			& 25.89
			& 25.44
			& --
			& 209.39
			& 186.42
			& 7.09
			& \\
			
			\bottomrule
		\end{tabular}%
	}
	
	\vspace{2pt}
\end{table*}

\subsection{Performance Comparison Between ContextAuth and Representative CA Models}
\label{sec:ca-performance-comparison}

Table~\ref{tab:model_comparison} compares ContextAuth with oracle task routing, application-conditioned authentication, a global authenticator, and a random-expert baseline at both window and event levels. Besides authentication metrics, it reports false alarms, security misses, and decision latency. We use the data collected by the author in Section~\ref{sec:router_methodology} to build the Oracle Model.

At the window level, ContextAuth achieves FAR, FRR, EER, and AUC of $3.73\%$, $3.15\%$, $3.56\%$, and $97.90\%$, respectively. Compared with the Global Model, it reduces FAR, FRR, and EER by $5.50$, $5.62$, and $5.50$ percentage points ($59.59\%$, $64.08\%$, and $60.71\%$ relative reductions), while improving AUC by $4.45$ percentage points. Meanwhile, ContextAuth approaches the oracle upper bound, with only $0.09$, $0.08$, and $0.08$ percentage-point gaps in FAR, FRR, and EER, and a $0.07$ percentage-point AUC gap. Both achieve the same detection latency of $1.06\,\mathrm{s}$. This near-oracle performance is consistent with its $99.73\%$ expert-activation rate, demonstrating that ContextAuth effectively captures task-specific authentication without requiring oracle routing.

The App Model provides limited improvement over the Global Model, reducing FAR from $9.23\%$ to $6.28\%$ and increasing AUC from $93.45\%$ to $97.96\%$, but yielding higher FRR and EER of $14.36\%$ and $8.86\%$. Compared with ContextAuth, it increases FAR, FRR, and EER by $2.55$, $11.21$, and $5.30$ percentage points, respectively, and produces $1033.92$ false alarms per hour versus $226.80$ for ContextAuth. These results indicate that application-level conditioning is insufficient because different tasks within the same application may exhibit distinct behavioral patterns.

The random-expert baseline further verifies the importance of context-aware expert selection. Although it has the same expert-activation rate as ContextAuth, random routing increases FAR, FRR, and EER to $30.97\%$, $27.33\%$, and $27.24\%$, while reducing AUC to $77.78\%$. This confirms that the performance gain originates from accurate context-expert matching rather than simply activating multiple experts.

Finally, the validation-selected $y$-of-$x$ ($y=5,x=10$) policy improves event-level robustness by aggregating ten window-level decisions within each $5\,\mathrm{s}$ interval. For ContextAuth, this aggregation reduces FAR, FRR, and EER to $1.84\%$, $1.71\%$, and $1.76\%$, corresponding to relative reductions of $50.7\%$, $45.7\%$, and $50.6\%$.

\subsection{Impact of incorrect routing on CA}
\label{sec:incorrect_routing}

To isolate the downstream cost of routing errors, we compare authentication performance under an incorrect expert assignment with that under the corresponding correct assignment. Figure~\ref{fig:false_router_impact} reports both the impact conditioned on a routing error and the impact weighted by the empirical frequency of that error in the CA evaluation split. All metric differences are reported in percentage points.

Conditioned on an incorrect route, the average EER increase ranges from $5.87$ points for $I_0$ to $43.42$ points for $I_1$; the corresponding AUC decrease ranges from $1.40$ to $42.83$ points. The effect is asymmetric across tasks. Incorrect routing for $I_3$ produces the largest FAR increase ($66.99$ points), whereas incorrect routing for $I_1$ produces the largest FRR increase ($60.10$ points). The EER increases for $I_2$, $I_3$, and $I_4$ are $19.91$, $42.43$, and $36.86$ points, respectively. Thus, selecting an incompatible expert can substantially weaken either security or usability, depending on the interaction semantic.

After weighting by the observed routing-error frequency, the end-to-end effect is considerably smaller. For $I_1$--$I_4$, the weighted EER increases are $0.68$, $0.47$, $0.54$, and $0.63$ points, while the weighted AUC decreases are $0.67$, $0.34$, $0.47$, and $0.52$ points. The largest weighted FAR and FRR increases are $0.86$ points for $I_3$ and $0.94$ points for $I_1$, respectively; $I_0$ contributes no weighted degradation on this split. These results show that routing errors are infrequent but not benign. High top-$k$ coverage and global fallback therefore serve as security-relevant safeguards rather than solely as accuracy optimizations.

\subsection{Joint Selection of $K_{\max}$ and the Cumulative-Mass Threshold}
\label{sec:routing_threshold_selection}

We jointly select $K_{\max}$ and the cumulative-mass threshold $p$ by sweeping $K_{\max}\in\{1,\ldots,5\}$ and $p\in\{0.75,0.80,0.85,0.90,0.95,1.00\}$ on the validation set. As shown in Figure~\ref{fig:threshold_selection}, routes that cannot accumulate probability mass $p$ within $K_{\max}$ candidates fall back to the global model.

The best validation EER is $3.23\%$, obtained with Top-3 + Global at $p=0.90$. At the same threshold, Top-1 and Top-2 yield EERs of $6.92\%$ and $5.27\%$, while increasing the candidate-set size to four or five raises the EER to $3.87\%$ and $4.04\%$, respectively. Thus, Top-3 improves over Top-4 and Top-5 by $0.64$ and $0.81$ percentage points. This result is consistent with Table~\ref{tab:router_top_k}, where top-3 achieves a test macro recall of $0.9966$ and a top-$k$ accuracy of $0.9981$, while limiting the nominal fan-out to $60\%$ of the expert pool.

Within the Top-3 configuration, the EER decreases from $5.18\%$ at $p=0.75$ to $3.23\%$ at $p=0.90$, then increases to $4.98\%$ at $p=0.95$ and $9.06\%$ at $p=1.00$. We therefore adopt \emph{Top-3 + Global} with $p=0.90$, which provides the lowest validation EER while maintaining high candidate coverage, bounded expert fan-out, and a conservative fallback for uncertain routes.

\begin{table}[t]
	\centering
	\small
	\caption{Window-level and event-level false acceptance performance under different attack methods. Event-level decisions are produced every 5\,s using a $y$-of-$x$ aggregation rule.}
	\label{tab:attack_far_comparison}
	\begin{tabular}{cccc}
		\toprule
		\textbf{Metric}
		& \makecell{\textbf{Random}\\\textbf{Imitation}}
		& \makecell{\textbf{Observational}\\\textbf{Imitation}}
		& \makecell{\textbf{Replay}\\\textbf{Attack}} \\
		\midrule
		
		Window\\FAR
		& 3.73 \%
		& 6.24 \%
		& 22.98 \% \\
		\midrule
		
		Window\\Misses
		& 268.56 /h
		& 449.28 /h
		& 1654.56 /h \\
		\midrule
		
		Event\\FAR
		& 1.84 \%
		& 3.06 \%
		& 20.53 \% \\
		\midrule
		
		Event\\Misses
		& 13.25 /h
		& 22.03 /h
		& 147.82 /h \\
		
		\bottomrule
	\end{tabular}
\end{table}

\begin{table}[t]
	\centering
	\small
	\caption{Server-side router latency (ms).}
	\label{tab:router_cost}
	\begin{tabular}{lrrr}
		\toprule
		\textbf{Component} & \textbf{P50} & \textbf{P95} & \textbf{P99} \\
		\midrule
		Feature extraction
		& 0.094 & 2.005 & 2.340 \\
		Window construction
		& 0.185 & 0.223 & 0.259 \\
		HGB inference
		& 4.691 & 5.316 & 6.221 \\
		\bottomrule
	\end{tabular}
	\vspace{1mm}
	
	\parbox{0.95\columnwidth}{%
		\scriptsize
		\textit{Note:} Feature extraction is measured on parsed server-side
		observations; window construction is non-incremental.
		HGB inference uses batch size 1, one CPU thread, and a warm model.
	}
\end{table}

\subsection{Active Adversarial Attack Defense Experiment}
\label{sec:adversarial_evaluation}

We evaluate ContextAuth under the three adversarial capabilities defined in Section~\ref{sec:threat_model}: random imitation without victim-specific observations, observational imitation after observing the victim, and victim-specific behavior-channel replay. Table~\ref{tab:attack_far_comparison} reports both per-window and temporally aggregated results.

Under random imitation, the window-level and event-level FARs are $3.73\%$ and $1.84\%$, respectively. Observational imitation increases these values to $6.24\%$ and $3.06\%$, showing that victim-specific observation improves the attack but does not eliminate the discrimination provided by the behavior-only experts. Event aggregation reduces FAR by approximately $51\%$ relative to window-level decisions for both imitation attacks. The resulting accepted-impostor event rates are $13.25$ and $22.03$ per hour for random and observational imitation, respectively.

Behavior-channel replay is substantially stronger, yielding a window-level FAR of $22.98\%$ and an event-level FAR of $20.53\%$. Temporal aggregation reduces the replay FAR by only $2.45$ percentage points, resulting in $147.82$ accepted-impostor events per hour. Although behavior-channel replay substantially weakens the defensive capability of ContextAuth, the CA system still provides markedly stronger protection than the global authentication model under this attack~\cite{mohamed2016smashed,rahman2013snoop,song2022pistis,mayrhofer2021adversary}. This result reveals an important limitation of temporal voting: it can suppress isolated impostor matches, but offers only limited protection when consecutive decisions contain correlated, victim-derived evidence.

\begin{table}[t]
	\centering
	\small
	\caption{Comparison of training and inference efficiency under different
		model activation strategies.}
	\label{tab:training_inference_efficiency}
	\begin{tabular}{@{}lccc@{}}
		\toprule
		\textbf{Strategy}
		& \textbf{Model Size}
		& \makecell{\textbf{Training} \\ \textbf{Time (s)}}
		& \makecell{\textbf{Inference Time} \\ \textbf{P50 / P95 (ms)}} \\
		\midrule
		Global only
		& \textbf{0.121 MB}
		& \textbf{116.969}
		& \textbf{3.935 / 4.445} \\
		
		Global + 5 experts
		& 0.767 MB
		& 170.052
		& 4.294 / 4.570 \\
		\bottomrule
	\end{tabular}

\end{table}

\begin{table}[t]
	\centering
	\small
	\caption{Client-side resource overhead.}
	\label{tab:client_overhead}
	\begin{tabular}{lc}
		\toprule
		\textbf{Metric} & \textbf{Measurement} \\
		\midrule
		Bandwidth usage   	& 29.73 KB/s \\
		CPU usage         	& 5.62 \%  \\
		Memory usage     	& 143.5 MB \\
		Battery drain rate  & 3.43 \%/h  \\
		\bottomrule
	
	\end{tabular}
\end{table}

\subsection{Runtime Overhead and System Efficiency}
\label{sec:runtime_overhead}

\paragraph{Server-side routing cost.}
We separately benchmark feature extraction from parsed UI observations, causal-window construction, and warm batch-1 HistGradientBoosting inference on one CPU thread. As shown in Table~\ref{tab:router_cost}, their P95 latencies are $2.005$, $0.223$, and $5.316\,\mathrm{ms}$, respectively; the corresponding P99 latencies are $2.340$, $0.259$, and $6.221\,\mathrm{ms}$. Router inference is the dominant measured component, but every individual component remains below $6.3\,\mathrm{ms}$ at P99.

\paragraph{Authentication-model efficiency.}
Table~\ref{tab:training_inference_efficiency} compares the global-only strategy with the conditional deployment of the global model and five task experts. The aggregate checkpoint size increases from $0.121$ to $0.767\,\mathrm{MB}$, while the average training time increases from $116.969$ to $170.052\,\mathrm{s}$. By comparison, under conditional expert activation, the measured inference latency increases only modestly, from $3.935/4.445\,\mathrm{ms}$ to $4.294/4.570\,\mathrm{ms}$ at P50/P95. Thus, the larger model ensemble incurs additional offline storage and training costs without requiring every stored model to be evaluated for each decision. The selected adaptive policy sets $K_{\max}=3$, thereby limiting the task-expert fan-out to at most three and avoiding unconditional execution of the full expert set. Depending on the cumulative posterior probability mass, each decision may activate one, two, or three task experts, or fall back to the global model.

\paragraph{Client-side overhead.}
Table~\ref{tab:client_overhead} reports a bandwidth rate of $29.73$ KB/s, average CPU utilization of $5.62\%$, memory usage of $143.5\,\mathrm{MB}$, and battery drain of $3.43\%$ per hour for the prototype collector. These values show that the server-side computation is modest, while continuous sensing, UI collection, and transmission remain the primary deployment costs. Because client overhead depends on hardware, operating-system scheduling, radio conditions, and the foreground workload, these measurements are prototype-level point estimates rather than device-independent bounds.

\section{Discussion}
\paragraph{What task conditioning contributes.}
The results support the central hypothesis that behavioral evidence is easier to interpret after conditioning on the interaction that generated it. Within the evaluated five-task closed set, sanitized UI structure provides a strong routing signal across held-out applications, and the routed authenticator substantially reduces error relative to a single global model. The small gap to oracle task routing suggests that, under the evaluated conditions, residual router errors are not the dominant source of authentication error. This is evidence for task-semantic conditioning, not for UI structure as an identity biometric: the router produces no identity score, and every acceptance decision remains grounded in behavior-only expert outputs.

\paragraph{Routing is nevertheless security-sensitive.}
Context changes the decision function by selecting and weighting experts. Our error-conditioned analysis shows that an incompatible route can sharply increase FAR, FRR, or EER, even when its average end-to-end impact is small because routing errors are infrequent. Routing integrity therefore cannot be reduced to top-1 classification accuracy. A deployment should also monitor posterior concentration, route stability, context freshness, and disagreement between routed and global scores. The current fallback handles missing or diffuse context, but a high-confidence out-of-distribution or adversarially crafted interface may still select an unsuitable expert. Open-set task detection, route-consistency checks, and attacker-controlled UI evaluations are important extensions.

\paragraph{Temporal policy and operational response.}
Temporal aggregation suppresses isolated errors but introduces a direct security--usability trade-off: a longer horizon can reduce event-level FAR and FRR while delaying takeover response, and correlated victim-derived evidence limits the benefit of voting under replay. A negative event should therefore not necessarily cause an immediate device lock. The score can instead drive graded responses, such as shortening credential timeouts, suppressing sensitive notifications, or requiring step-up authentication for protected actions. Future evaluations should report tail detection delay, the probability that an attacker remains accepted beyond fixed horizons, and the mean time between false reauthentication events.

\section{Conclusion}
We presented ContextAuth, a continuous-authentication architecture that uses privacy-minimized UI structure to infer task semantics and route inertial behavior to task-specific, behavior-only verification experts. By separating the context and identity channels, the design uses UI information to explain how behavioral evidence was generated without treating the interface itself as proof of identity. In the evaluated closed-set setting, the router achieved a test macro-$F_1$ of $99.15\%$, and ContextAuth reduced window-level EER from $9.06\%$ for a global authenticator to $3.56\%$, approaching oracle task routing. Temporal aggregation further reduced event-level EER to $1.76\%$.

\ifdefined\AnonymousSubmission
\section*{Acknowledgments}

This research was supported by [Funding Agency Omitted for Blind Review].
\else
\fi

\cleardoublepage
\appendix

\cleardoublepage

\section*{Ethical Considerations}
\paragraph{Human Participant Oversight and Consent.}
The end-to-end evaluation used real mobile interaction data from 32 participants, while the controlled routing corpus was collected by one of the authors.
We informed all participants about the procedures and purpose of the experiment, including the continuous collection of inertial measurement data and cleaned UI structural observations, the purpose of conducting behavioral authentication research, the expected retention and sharing of derivative research artifacts, and the possibility that behavioral signals may function as biometric data. 
Participants could request to end the experiment at any time and have all of the data they uploaded deleted.

\paragraph{Data Minimization and Confidentiality.}
Android accessibility data may expose highly sensitive interface content before anonymization. Therefore, before serialization or transmission, ContextAuth applies a deterministic, version-controlled anonymization policy on-device. The production payload excludes package names and Activity names, exact resource and node identifiers, screen and input text, content description values, window titles, password node attributes, text length, cursor position, touch coordinates and trajectories, pressure, contact area, audio, network payloads, and location information. The transmitted context contains only coarse-grained widget categories, quantized geometric information, boolean states and capabilities, tree depth, and observation-quality metadata. Application provenance information retained solely for constructing application-disjoint evaluation splits is isolated in an audit manifest and excluded from router features. Logs are sent over authenticated encrypted channels and stored after anonymization within the corporate local area network.
\newpage

\section*{Open Science}
We fully acknowledge the contributions of open source to the development of the field of computer science. We have made our relevant experimental code publicly available through Anonymous 4OpenScience at:
\begin{center}
	\url{https://anonymous.4open.science/r/ContextAuth-Security27}
\end{center}

The system comprises two core components: (1) an Android application responsible for collecting sensor and user-interface data and de-identifying the collected data; and (2) a server-side pipeline that supports data preprocessing, model training, and inference.

\begin{table}[h]
	\centering
	\scriptsize
	\caption{Public upstream or reference repositories for model families evaluated in this paper.}
	\label{tab:open_science_model_repositories}
	\setlength{\tabcolsep}{3pt}
	\renewcommand{\arraystretch}{1.08}
	\begin{tabularx}{\columnwidth}{@{}p{0.27\columnwidth}p{0.33\columnwidth}X@{}}
		\toprule
		\textbf{Models/components} & \textbf{Public GitHub repository} & \textbf{Relationship to this paper} \\
		\midrule
		Logistic regression; HistGradientBoosting; random forest; extra trees
		& \url{https://github.com/scikit-learn/scikit-learn}
		& Public estimator implementations; the artifact pins the exact package version and hyperparameters. \\
		\addlinespace
		Tiny MLP; AE; Siamese-1C
		& \url{https://github.com/pytorch/pytorch}
		& Implemented as custom PyTorch models. No external repository is claimed as the exact implementation. \\
		\addlinespace
		VAE
		& \url{https://github.com/pytorch/examples/tree/main/vae}
		& Public VAE reference; the artifact contains the exact one-dimensional sensor adaptation used in the comparison. \\
		\addlinespace
		WAE--MMD
		& \url{https://github.com/tolstikhin/wae}
		& Original public WAE implementation and objective reference; the exact sensor-window implementation is included in the artifact. \\
		\addlinespace
		TCN backbone
		& \url{https://github.com/locuslab/TCN}
		& Architectural reference for causal dilated residual convolutions; ContextAuth uses a custom implementation and configuration. \\
		\addlinespace
		Deep SVDD objective
		& \url{https://github.com/lukasruff/Deep-SVDD-PyTorch}
		& Public reference for the one-class Deep-SVDD objective; the artifact provides the exact TCN--SVDD combination used here. \\
		\bottomrule
	\end{tabularx}
\end{table}

\begin{table*}[t]
	\centering
	\small
	\caption{Types of Collected UI Data}
	\label{tab:ui_data_types_en}
	\renewcommand{\arraystretch}{1.15}
	\begin{tabularx}{\textwidth}{
			>{\raggedright\arraybackslash}p{0.14\textwidth}
			>{\raggedright\arraybackslash}p{0.35\textwidth}
			>{\raggedright\arraybackslash}X}
		\toprule
		\textbf{Category} & \textbf{UI Data Fields} & \textbf{Brief Description} \\
		\midrule
		
		Event identity
		& \code{event_id}, \code{event_type}
		& Unique event identifier and event type, such as click, scroll, text change, window change, or foreground snapshot. \\
		
		Timing
		& \code{event_time_wall_millis}
		& Wall-clock time at which the UI event occurred; text-change timestamps are quantized to reduce keystroke-timing leakage. \\
		
		Foreground application
		& \code{app_package_name}, \code{foreground_activity_class_name}, \code{foreground_component_name}
		& Package, Activity class, and component of the foreground application. \\
		
		Device context
		& \code{input_method_visible}, \code{coarse_orientation}
		& Visibility of the soft keyboard and the coarse screen orientation. \\
		
		Node identity
		& \code{node_id}, \code{class_name}, \code{viewIdResourceName}
		& Local node identifier, runtime widget class, and developer-assigned resource ID. \\
		
		UI hierarchy
		& \code{root_nodes}, \code{child_count}, \code{depth}
		& Root-node collection, number of child nodes, and depth of each node in the UI tree. \\
		
		Spatial layout
		& \code{bounds_grid}
		& Quantized on-screen node boundary represented by left, top, right, and bottom coordinates. \\
		
		Interaction capabilities
		& \code{clickable}, \code{long_clickable}, \code{editable}, \code{scrollable}, \code{checkable}
		& Whether a node supports clicking, long-clicking, editing, scrolling, or checking. \\
		
		Node states
		& \code{checked}, \code{enabled}, \code{focused}, \code{selected}, \code{visible_to_user}
		& Current checked, enabled, focused, selected, and user-visible states of a node. \\
		
		Supported actions
		& \code{actions_summary}
		& Summary of supported actions, including click, long click, edit, scroll, and check. \\
		
		Input category
		& \code{input_type_category}
		& Coarse input category of an editable node without retaining entered content. \\
		
		Content presence
		& \code{has_text}, \code{has_content_description}
		& Indicates only whether text or a content description exists; neither content nor length is retained. \\
		
		Event source
		& \code{event_type_id}, \code{event_type_name}, \code{event_package_name}, \code{source_class_name}
		& Type identifier, type name, source package, and source widget class of the underlying accessibility event. \\
		
		Content changes
		& \code{content_change_types}, \code{content_change_type_names}
		& Changes involving the UI subtree, text, content description, state description, or panes. \\
		
		Window changes
		& \code{window_changes}, \code{window_change_type_names}
		& Window addition, removal, bounds, layer, active-state, and focus changes. \\
		
		Scrolling properties
		& \code{scroll_x}, \code{scroll_y}, \code{scroll_delta_x}, \code{scroll_delta_y}, \code{max_scroll_x}, \code{max_scroll_y}
		& Current scroll position, per-event scroll displacement, and maximum scroll range. \\
		
		List structure
		& \code{from_index}, \code{to_index}, \code{item_count}, \code{current_item_index}, \code{record_count}
		& Visible item range, total number of items, current item, and number of event records. \\
		
		Event properties
		& \code{action}, \code{movement_granularity}, \code{parcelable_data_present}, \code{full_screen}, \code{important_for_accessibility}
		& Event action, movement granularity, auxiliary-data presence, full-screen state, and accessibility importance. \\
		
		Redaction summary
		& \code{redaction_summary}
		& Counts of removed password nodes, editable text, ordinary text, content descriptions, and window titles. \\
		
		Structural statistics
		& \code{editable_count}, \code{scrollable_count}, \code{clickable_count}, \code{node_class_histogram}
		& Numbers of editable, scrollable, and clickable nodes, together with the widget-class histogram. \\
		
		Context features
		& \code{keyboard_visible_estimated}, \code{media_like_score}, \code{list_like_score}, \code{form_like_score}, \code{game_like_score}
		& Structural estimates of keyboard visibility and similarity to media, list, form, and game interfaces. \\
		
		Context estimation
		& \code{estimated_context_category}
		& Interaction context heuristically estimated from the event type and UI structure. \\
		
		Touch timing
		& \code{event_type}, \code{event_time_uptime_millis}, \code{event_time_wall_millis}, \code{collected_at_wall_millis}
		& Start and end timing of touch interactions; coordinates, trajectories, pressure, and contact size are not collected. \\
		
		\bottomrule
	\end{tabularx}
\end{table*}

\begin{table*}[t]
	\centering
	\small
	\caption{Composition of the 78-D sanitized UI representation.}
	\label{tab:router_78_summary_dimensions}
	\setlength{\tabcolsep}{5pt}
	\renewcommand{\arraystretch}{1.15}
	
	\renewcommand{\tabularxcolumn}[1]{m{#1}}
	
	\begin{tabularx}{\textwidth}{
			@{}
			>{\raggedright\arraybackslash}m{0.19\textwidth}
			>{\raggedright\arraybackslash}m{0.25\textwidth}
			>{\centering\arraybackslash}m{0.10\textwidth}
			>{\raggedright\arraybackslash}X
			@{}
		}
		\toprule
		\textbf{Feature group} 
		& \textbf{Representative source fields} 
		& \textbf{Dimensions} 
		& \textbf{Description} \\
		\midrule
		
		UI-tree structure
		& \texttt{root\_nodes}, \texttt{depth}, \texttt{child\_count}
		& 9
		& Summarizes UI-tree size and hierarchy via node counts, depth, child counts, and leaf-node ratio. \\
		
		Node capabilities and states
		& \texttt{clickable}, \texttt{editable}, \texttt{scrollable},
		\texttt{checkable}, \texttt{checked}, \texttt{enabled},
		\texttt{focused}, \texttt{selected}, \texttt{visible\_to\_user},
		\texttt{long\_clickable}, text presence, and content-description presence
		& 12
		& Fractions of nodes with each Boolean capability, state, or content-presence indicator; textual values are excluded. \\
		
		Supported actions
		& \texttt{actions\_summary}
		& 5
		& Fractions of nodes supporting click, long-click, scroll, check, and edit actions. \\
		
		Coarse widget roles
		& Coarse mapping of \texttt{class\_name}
		& 25
		& Proportions of fixed widget families such as text, image, button, input, list, scroll, web, surface, and layout. \\
		
		Spatial geometry
		& \texttt{bounds\_grid}
		& 22
		& Summarizes bound coverage, normalized size and position statistics, and occupancy over a $3\times3$ grid. \\
		
		Tree observation quality
		& Snapshot count, staleness, carry-forward status, and truncation status
		& 4
		& Summarizes observation recency, tree carry-forward, and traversal truncation. \\
		
		Tree temporal dynamics
		& Consecutive structural UI-tree summaries
		& 1
		& Mean $L_1$ structural change between consecutive UI-tree snapshots. \\
		
		\midrule
		\textbf{Total}
		& \multicolumn{1}{c}{--}
		& \textbf{78}
		& \textbf{73 snapshot-level structural and 5 window-level quality or temporal features.} \\
		
		\bottomrule
	\end{tabularx}
\end{table*}

\begin{table*}[t]
\centering
\small
\caption{Data Excluded from the Final \code{no_event} Router Input}
\label{tab:router_excluded_features_en}
\renewcommand{\arraystretch}{1.15}
\begin{tabularx}{\textwidth}{
		>{\raggedright\arraybackslash}p{0.14\textwidth}
		>{\raggedright\arraybackslash}p{0.35\textwidth}
		>{\raggedright\arraybackslash}X}
	\toprule
	\textbf{Category} & \textbf{Excluded Fields or Features} & \textbf{Brief Rationale} \\
	\midrule
	
	Accessibility event content
	& \code{event_type}, input-method state, content/window changes, actions, scrolling, list-range, and event-state properties
	& Removed by \code{no_event}: 33 event-type and 57 event-detail dimensions. \\
	
	Event timing and availability
	& \code{window_event_count_log}, \code{window_event_rate_log}, \code{window_no_event}, \code{window_last_event_staleness}
	& Removed by \code{no_event}: 4 dimensions. Overall, \code{no_event} removes $33 + 57 + 4 = 94$ dimensions from the 391-dimensional full representation. \\
	
	Identifiers and application provenance
	& Record, node, batch, session, and device IDs; package, Activity, component, and event-source identities
	& Never used as inputs, preventing direct recording, device, session, or application memorization. \\
	
	Fine-grained identity and content
	& \code{viewIdResourceName}, exact class names, text, content descriptions, and window titles
	& Exact identities and textual content are excluded; only coarse widget roles and content-presence indicators are retained. \\
	
	Absolute timestamps
	& Wall-clock, uptime, collection, and batch timestamps
	& Used only for ordering, causal window construction, split boundaries, and relative staleness, not as model values. \\
	
	Heuristic and device context
	& Input category, orientation, keyboard estimates, context scores, and \code{estimated_context_category}
	& Excluded to avoid target leakage and dependence on app-generated context heuristics or device state. \\
	
	Audit-only metadata and summaries
	& \code{redaction_summary} and precomputed structural counts or histograms
	& Used only for privacy checks or audit; structural ratios are recomputed from redacted UI trees. \\
	
	Touch and sensor data
	& Touch timing or trajectories, inertial measurements, and other sensor samples
	& Excluded from feature extraction and model evaluation. \\
	
	\bottomrule
\end{tabularx}
\end{table*}

\cleardoublepage

\bibliographystyle{plainurl}
\bibliography{ref}

\end{document}